\documentclass[11pt]{article}
\usepackage[margin=1in]{geometry}
\usepackage{amsmath,amssymb,amsthm,mathtools}
\usepackage{booktabs,array,microtype,enumitem}
\usepackage[dvipsnames]{xcolor}
\usepackage{tikz}
\usetikzlibrary{arrows.meta,positioning,fit,backgrounds,calc,decorations.pathreplacing}
\usepackage[colorlinks=true,linkcolor=MidnightBlue,citecolor=MidnightBlue,urlcolor=MidnightBlue]{hyperref}
\newtheorem{theorem}{Theorem}
\newtheorem{lemma}[theorem]{Lemma}
\newtheorem{proposition}[theorem]{Proposition}
\newtheorem{corollary}[theorem]{Corollary}
\theoremstyle{definition}

\newtheorem{remark}[theorem]{Remark}
\newcommand{\ket}[1]{\lvert#1\rangle}
\newcommand{\bra}[1]{\langle#1\rvert}
\newcommand{\opnorm}[1]{\lVert#1\rVert_{\mathrm{op}}}
\newcommand{\OR}{\operatorname{OR}}
\newcommand{\F}{\mathbb F}
\newcommand{\Tr}{\operatorname{Tr}}

\begin{document}
\title{Size--accuracy tradeoffs for constant-depth multi-controlled Toffolis with fanouts}
\author{Hengyun Zhou\\[0.35em]
\normalsize Department of Electrical Engineering and Computer Science,\\
\normalsize Massachusetts Institute of Technology, Cambridge, MA 02139, USA}
\date{}
\maketitle

\begin{abstract}
Reducing the depth of quantum circuits is of both fundamental and practical interest: shallow circuits probe the limits of parallel quantum computation while minimizing execution time and decoherence. Recent work has shown that, with unbounded quantum fanout, any quantum unitary can be implemented in constant depth; however, the spacetime efficiency of such constructions, captured by total circuit size, remains poorly understood. Here, we establish size--accuracy tradeoffs for implementing $n$-qubit multi-controlled Toffoli gates (equivalently, quantum OR gates), a key algorithmic subroutine and foundational building block, in the $\mathrm{QNC}_f^0$ model of constant-depth quantum circuits with unbounded fanout. For exact implementations and approximations with exponentially small error, we prove a superlinear lower bound on total gate arity, even with unrestricted clean ancillas. Our proof generalizes the light-cone argument by expanding large fanouts into branch histories, isolating many disjoint light cones with few history dependencies, and constructing a witness that separates the circuit from the target gate. Conversely, for superpolynomially small coherent error, we construct constant-depth circuits with linear total gate arity via a linear-size compression to a sublinear-size exact OR based on quantum analogs of locally computable small-bias generators. These results resolve open questions of H\o yer and \v Spalek and of Takahashi and Tani, revealing tradeoffs between circuit size and accuracy in constant-depth quantum computation.
\end{abstract}

\setcounter{tocdepth}{1}
\tableofcontents
\clearpage

\section{Introduction and overview}\label{sec:intro}

\subsection{The power and physical cost of constant-depth quantum computation}\label{sec:intro-motivation}

Circuit depth is a fundamental measure of the complexity of quantum computation, characterizing the extent to which a computation can be parallelized. In circuits built from gates of bounded arity ($\mathrm{QNC}^0$~\cite{moore2001parallel}), elementary light-cone arguments impose logarithmic depth lower bounds even on simple operations that depend on all $n$ input qubits. Equipping constant-depth circuits with unbounded quantum fanout (which copies one computational-basis control qubit onto arbitrarily many targets in a single layer, defining the class $\mathrm{QNC}_f^0$~\cite{moore1999quantum,green2002counting,hoyer2005quantum}) fundamentally changes this picture. Early constructions showed that fanout enables constant-depth quantum circuits for threshold functions, sorting, and arithmetic~\cite{hoyer2005quantum,takahashi2016collapse}. More recently, constant-depth circuits have been shown to approximate random unitaries and unitary designs~\cite{foxman2026random}, to implement arbitrary quantum unitaries exactly when granted unbounded fanout and exponentially many ancillas~\cite{nehoran2026all}, and to flatten bounded-arity Clifford+$T$ circuits of depth $D$ into exact constant-depth circuits with fanout and width $\mathrm{poly}(n)\,2^{O(D^2)}$~\cite{folkertsma2026shallow}. Such fanouts can be implemented in constant depth using mid-circuit measurement and classical feedforward~\cite{browne2011computational,pham2012d,piroli2021quantum,baumer2023efficient,baumer2024measurement,buhrman2024state}, with total circuit size scaling linearly with the number of targets, making them relevant to practical architectures as well.

Despite this striking progress on parallelizability, considerably less is understood about the spacetime resource overhead associated with depth reduction. Understanding this overhead is essential for constant-depth quantum circuits to be practically useful:
\begin{itemize}[leftmargin=1.5em,itemsep=0.35em]
\item \emph{Fault-tolerant execution.} In practical devices with a fixed qubit budget, execution time is constrained by the total spacetime volume. In fault-tolerant architectures where speed is limited by magic-state production or the throughput of logical operations, higher total resource consumption can even lengthen execution time despite a reduction in logical circuit depth.
\item \emph{Noise accumulation.} A common physical motivation for constant-depth quantum circuits is to limit noise accumulation. Under an independent local noise model~\cite{gottesman2009introduction}, however, the expected number of faults scales with the full spacetime volume of a computation and depends on both width and depth. Consequently, if reducing depth increases the total spacetime volume, parallelization can worsen overall resilience to noise.
\item \emph{Physical cost of gate arity.} Although an unbounded fanout acting on arbitrarily many qubits has constant logical depth, its physical implementation generally consumes resources that scale with its support. In surface-code lattice surgery, for instance, a multi-target CNOT can be realized using a joint logical Pauli measurement whose weight scales linearly with the number of targets~\cite{fowler2018low,litinski2019game}. This concrete physical example motivates tracking the support size of each fanout gate, while leaving open any further architecture-dependent overhead of executing the measurements themselves.
\end{itemize}
These considerations motivate measuring circuit size by the \emph{total gate arity} $S$, defined as the sum of the arities of all elementary gates in the circuit, closely mirroring the active-volume cost metric~\cite{gidney2019how,litinski2022active}. Because gates within a single layer act on pairwise disjoint supports, any depth-$D$ circuit touching $Q$ active qubits obeys $Q \le S \le QD$. At constant depth, total gate arity is therefore equivalent up to constant factors to both the number of active qubits and the spacetime volume $QD$. This brings us to a central question:
\begin{quote}
\emph{When can a quantum computation be parallelized to constant depth without an asymptotic increase in circuit size?}
\end{quote}

\subsection{Multi-controlled Toffoli gates and prior work}\label{sec:intro-mct}

The $n$-qubit multi-controlled Toffoli gate (equivalently, the reversible quantum $\OR_n$ oracle up to single-qubit $X$ conjugations on the inputs and target) provides a canonical testbed for this question from both complexity-theoretic and algorithmic viewpoints.

\paragraph{Circuit complexity.}
The $\OR_n$ function is among the simplest Boolean functions exhibiting a global dependence on all $n$ input bits. It is also a foundational building block for constant-depth quantum circuits with fanout, appearing directly in constructions of threshold functions and, through them, more elaborate arithmetic operations~\cite{hoyer2005quantum,takahashi2016collapse}.

\paragraph{Quantum algorithms.}
Multi-controlled gates arise naturally whenever a quantum algorithm must coherently distinguish a single computational basis state from its orthogonal complement. Two prominent examples illustrate their ubiquity:
\begin{itemize}[leftmargin=1.5em,itemsep=0.35em]
\item \emph{Grover search and amplitude amplification.} The diffusion operator in Grover's algorithm~\cite{grover1996fast} contains the reflection
\begin{equation*}
 R_0 = I - 2\ket{0^n}\bra{0^n},
\end{equation*}
which is precisely a multi-controlled phase gate up to single-qubit conjugations. More generally, amplitude amplification~\cite{brassard2002quantum} repeatedly applies such reflections interleaved with state preparation and its inverse.
\item \emph{Hamiltonian simulation and qubitization.} Quantum walk operators in qubitization~\cite{low2016hamiltonian} employ reflections about a prepared ancilla state. After conjugation by the state-preparation circuit, these reduce to reflections about the all-zero state of the ancilla register, which appear explicitly and repeatedly in fault-tolerant resource estimates for quantum chemistry~\cite{babbush2018encoding,lee2021even}.
\end{itemize}
These examples motivate studying multi-controlled Toffoli gates as an important standalone primitive.

As a baseline, a balanced binary tree of ordinary Toffoli gates implements $\OR_n$ exactly with linear size $O(n)$ and logarithmic depth $O(\log n)$~\cite{barenco1995elementary}, with recent constructions achieving this scaling even with minimal ancillas~\cite{nie2024quantum,khattar2024rise}. The problem we are interested in here is whether the depth can be reduced from $O(\log n)$ to $O(1)$ using unbounded fanout while preserving this linear size.

\paragraph{Prior work.}
Previous constructions came remarkably close to achieving constant depth and linear size simultaneously, as summarized in the upper half of Table~\ref{tab:results}. H\o yer and \v Spalek~\cite{hoyer2005quantum} reduced the depth of exact linear-size $\OR_n$ from $O(\log n)$ all the way to $O(\log^* n)$. At constant depth, they also constructed approximate circuits achieving inverse-polynomial error $1/n$ with nearly linear size $O(n\log^{(s)} n)$ at depth $O(s)$, where $\log^{(s)}$ denotes the $s$-fold iterated logarithm~\cite{hoyer2005quantum}. Takahashi and Tani~\cite{takahashi2016collapse} subsequently achieved \emph{exact} constant-depth $\OR_n$ with size $O(n\log n)$, and more generally $O(n\log^{(s)} n)$ for every fixed positive integer $s$, with depth depending on $s$. At the opposite extreme of accuracy, for any fixed constant $r$, preparing $r$ independent uniformly random parity masks $\sum_i x_i r_i$ coherently in parallel (holding the masks in $O(rn) = O(n)$ workspace), flipping the answer on the nonzero-outcome branches, and uncomputing achieves constant depth and linear arity $O(rn) = O(n)$, but only constant coherent error $2\cdot 2^{-r/2}$~\cite[Appendix~A]{hoyer2005quantum} (a closely related randomized parity test yields a mixed-unitary Clifford+$T$ approximation of the multi-controlled Toffoli with exponentially fewer $T$ gates~\cite{gosset2025multi,mazumder2026ancilla}).

\begin{table}[t]
\centering
\footnotesize
\setlength{\tabcolsep}{4pt}
\renewcommand{\arraystretch}{1.25}
\begin{tabular}{@{}lllll@{}}
\toprule
Construction / Result & Depth & Total arity $S(n)$ & Error & Notes \\
\midrule
Toffoli tree & $O(\log n)$ & $O(n)$ & Exact & Bounded arity \\
H\o yer--\v Spalek~\cite{hoyer2005quantum} & $O(\log^* n)$ & $O(n)$ & Exact & Clean OR \\
H\o yer--\v Spalek~\cite{hoyer2005quantum} & $O(s)$ & $O(n\log^{(s)} n)$ & $1/n$ & Approximate \\
Takahashi--Tani~\cite{takahashi2016collapse} & $O_s(1)$ & $O(n\log^{(s)} n)$ & Exact & Uniform \\
Parity tests~\cite{hoyer2005quantum,gosset2025multi} & $O(1)$ & $O(n)$ & Fixed $\epsilon>0$ & Coherent, $O(n)$ ancillas \\
\midrule
\textbf{Thm.~\ref{thm:lower}} (Lower) & Fixed $D$ & $\le Cn$ & $\ge 2^{-\alpha n}$ (coh.) & Unrestricted ancillas, \\
 & & & $\ge 2^{-2\alpha n-1}$ (Bool.) & nonuniform, $\forall\alpha\in(0,1]$ \\
\textbf{Thm.~\ref{thm:upper}} (Parity/blocks) & $O_s(1)$ & $14n+o(n)$ & $\exp[-\exp(\Omega(\frac{\log n}{\log^{(s+1)} n}))]$ & Coherent, $o(n)$ ancillas, \\
 & & & & poly-time uniform \\
\textbf{Cor.~\ref{thm:nonuniform}} (Nonuniform) & $O_s(1)$ & $14n+o(n)$ & $\exp[-\Omega(n/(\log^{(s)} n)^5)]$ & Coherent, $o(n)$ ancillas, \\
 & & & & nonuniform (via~\cite{mossel2006on}) \\
\textbf{Thm.~\ref{thm:bell}} (Bell pairs) & $O(1+\eta^{-2})$ & $(9.5+\eta)n+o(n)$ & $\exp[-\Omega((\log n)^2)]$ & Coherent, $o(n)$ ancillas, \\
 & & & & poly-time uniform \\
\bottomrule
\end{tabular}
\caption{Progression of prior $\OR_n$ constructions alongside our lower and upper bounds in the one-qubit, CNOT, and unbounded fanout model. Here $s\ge 1$ is any fixed positive integer (with depth depending on $s$), $\log^{(s)}$ is the $s$-fold iterated logarithm, and $\eta>0$ is any fixed constant. At constant depth, total arity $S(n)$ coincides up to constant factors with active qubit count $Q$ and spacetime volume $QD$.}
\label{tab:results}
\end{table}

Both H\o yer and \v Spalek~\cite{hoyer2005quantum} and Takahashi and Tani~\cite{takahashi2016collapse} posed the open question of whether $\OR_n$ admits constant-depth circuits of linear size, either exactly or approximately. Note that H\o yer and \v Spalek work with log-space uniformity and typically a fixed gate basis (relaxed in~\cite[Sec.~6]{hoyer2005quantum}), whereas our upper bounds use polynomial-time uniformity and size-dependent dyadic rotations (while our lower bound holds nonuniformly in the arbitrary one-qubit gate model). A notable feature of the exact problem is how narrow the asymptotic gap can be: by choosing a sufficiently large constant depth, the Takahashi--Tani overhead $\log^{(s)} n$ can be made smaller than any fixed iterated logarithm. Consequently, even establishing a qualitative superlinear lower bound at fixed depth requires a technique capable of distinguishing linear size from arbitrarily slowly growing superlinear overheads.

\subsection{Our results}\label{sec:intro-results}

We give complementary answers to these open questions, establishing a separation between exact or exponentially accurate computation and superpolynomially accurate approximation for constant-depth $\OR_n$ at linear size in the one-qubit, CNOT, and unbounded fanout model. Formal definitions and theorem statements appear in Section~\ref{sec:model}, and a companion Lean~4 formalization of the main lower and upper bounds is available online~\cite{zhou2026lean}.

\paragraph{Lower bound (Theorem~\ref{thm:lower}).}
At every fixed depth $D$, exact quantum $\OR_n$ requires superlinear total gate arity $\omega(n)$, even with unrestricted zero-initialized clean ancillas, arbitrary single-qubit rotations, and nonuniform circuit families. Moreover, the obstruction extends quantitatively to approximate computation:
\begin{itemize}[leftmargin=1.5em,itemsep=0.25em]
\item Every fixed-depth, linear-size circuit has coherent oracle error $\epsilon \ge 2^{-\alpha n}$ for every fixed $\alpha\in(0,1]$ and all sufficiently large $n$; equivalently, $-\log\epsilon = o(n)$, excluding fixed-rate exponential error $2^{-\Omega(n)}$. The same error bound holds when charging only wide fanouts of arity at least $3$ (or at least $k+1$ with unlimited free $k$-qubit gates).
\item Every fixed-depth, linear-size unitary Boolean evaluator leaving arbitrary garbage on the inputs and workspace has worst-case Boolean error at least $2^{-2\alpha n - 1}$ for every fixed $\alpha\in(0,1]$ and all sufficiently large $n$.
\item Because active width $Q$ obeys $Q \le S \le QD$, the bound implies a superlinear lower bound on the number of workspace qubits and on circuit spacetime volume.
\end{itemize}

\paragraph{Upper bounds (Theorems~\ref{thm:upper}, \ref{thm:bell}, and Corollary~\ref{thm:nonuniform}).}
Conversely, constant depth and linear total gate arity are simultaneously achievable once the accuracy requirement is relaxed to superpolynomially small coherent error:
\begin{itemize}[leftmargin=1.5em,itemsep=0.25em]
\item Our primary constructions are deterministic polynomial-time uniform, act coherently as approximately clean oracles, and use only $o(n)$ fresh workspace qubits.
\item At total arity $14n+o(n)$, Theorem~\ref{thm:upper} achieves coherent error $\exp[-\exp(\Omega(\log n/\log^{(s+1)} n))]$ for every fixed integer $s\ge 1$ (with a $46$-layer asymptotic schedule at $s=1$). With an alternative Bell-pair construction, Theorem~\ref{thm:bell} reduces the leading arity coefficient to $(9.5+\eta)n+o(n)$ for any fixed $\eta>0$ at depth $O(1+\eta^{-2})$, with the weaker coherent error bound $\exp[-\Omega((\log n)^2)]$.
\item Nonuniformly, Corollary~\ref{thm:nonuniform} combines our coherent block-phase compiler with the sparse three-bit linear forms of Mossel, Shpilka, and Trevisan~\cite[Sec.~5 and Lemma~16]{mossel2006on} (which separate small and large supports in local small-bias generators) to achieve subexponential coherent error $\exp[-\Omega(n/(\log^{(s)} n)^5)]$, nearly matching the $-\log\epsilon = o(n)$ lower bound.
\end{itemize}

\paragraph{Interpretation.}
Exact parallelization of multi-controlled Toffoli gates to constant depth necessarily incurs an asymptotic size overhead, and fixed-rate exponential error $2^{-\Omega(n)}$ is likewise impossible at linear size. In particular, worst-case operator-norm guarantees at constant depth and linear arity cannot certify exponentially many ($O(2^{n/2})$) reflections as in full-register $n$-qubit Grover search (which calls for error well below $2^{-n/2}$, ruled out by Theorem~\ref{thm:lower} at $\alpha=1/4$). Nevertheless, linear size and sublinear fresh workspace suffice for negligible (superpolynomially small) coherent error, which supports polynomially many coherent applications inside a larger quantum algorithm (such as qubitization or polynomial-round amplitude amplification) with negligible accumulated approximation error. Our upper-bound constructions and concrete schedule layer counts are asymptotic guarantees whose proven girth-based error bounds become nontrivial only at very large $n$, so finite-size implementations require dedicated optimization (Section~\ref{sec:discussion}).

\subsection{Proof overview}\label{sec:overview}

We now outline the proof mechanisms behind our lower bound and our approximate linear-size constructions. Because the $n$-qubit multi-controlled Toffoli gate and the reversible $\OR_n$ oracle are equivalent up to single-qubit $X$ gates, we phrase the proof overview and subsequent technical sections in terms of $\OR_n$ for simplicity.

\subsubsection*{Overview of the lower-bound proof}

\begin{figure}[t!]
\centering
\begingroup%
\definecolor{lbA}{RGB}{31,94,170}%
\definecolor{lbB}{RGB}{204,110,20}%
\definecolor{lbC}{RGB}{40,130,70}%
\definecolor{lbIdeal}{RGB}{0,105,83}%
\definecolor{lbH}{RGB}{185,35,45}%
\begin{tikzpicture}[
  x=1cm, y=1cm,
  font=\footnotesize,
  wire/.style={line width=0.55pt},
  bgwire/.style={line width=0.55pt, black!40},
  gate/.style={draw, line width=0.5pt, fill=white, inner sep=1.4pt,
               minimum height=9pt, minimum width=9pt, font=\scriptsize},
  ptitle/.style={anchor=north west, inner sep=0pt, font=\small},
  ctrl/.pic={\fill (0,0) circle (1.6pt);},
  targ/.pic={\draw[line width=0.5pt, fill=white] (0,0) circle (3.2pt);
             \draw[line width=0.5pt] (-3.2pt,0)--(3.2pt,0) (0,-3.2pt)--(0,3.2pt);},
  brace/.style={decorate, decoration={brace, amplitude=3pt}, line width=0.5pt},
]

\begin{scope}[shift={(0,4.05)}]
\node[ptitle] at (0,5.3) {\textbf{(a)}~Fanouts as histories};

\foreach \y in {3.75,3.25,2.75,2.25} \draw[wire] (0.6,\y) -- (1.6,\y);
\node[anchor=east] at (0.55,3.75) {$c$};
\draw[brace] (0.45,2.1) -- (0.45,3.4) node[midway, left=3pt] {$J$};
\draw[wire] (1.1,3.75) -- (1.1,2.25);
\pic at (1.1,3.75) {ctrl};
\foreach \y in {3.25,2.75,2.25} \pic at (1.1,\y) {targ};

\node at (2.0,3.0) {$=$};
\node at (2.7,3.0) {$\displaystyle\sum_{h\in\{0,1\}}$};

\foreach \y in {3.75,3.25,2.75,2.25} \draw[wire] (3.4,\y) -- (4.7,\y);
\node[gate, draw=lbH] at (4.05,3.75) {$\ket{\textcolor{lbH}{h}}\!\bra{\textcolor{lbH}{h}}$};
\foreach \y in {3.25,2.75,2.25} \node[gate] at (4.05,\y) {$X^{\textcolor{lbH}{h}}$};

\coordinate (r)   at (5.2,3.0);
\coordinate (n0)  at (5.95,3.5);
\coordinate (n1)  at (5.95,2.5);
\coordinate (l00) at (6.7,3.75);
\coordinate (l01) at (6.7,3.25);
\coordinate (l10) at (6.7,2.75);
\coordinate (l11) at (6.7,2.25);
\begin{scope}[lbH, line width=0.5pt]
\draw (r) -- (n0) (r) -- (n1);
\draw (n0) -- (l00) (n0) -- (l01) (n1) -- (l10) (n1) -- (l11);
\fill (n0) circle (1.2pt) (n1) circle (1.2pt);
\node[font=\scriptsize] at (5.55,4.0) {$h_1$};
\node[font=\scriptsize] at (6.3,4.0) {$h_2$};
\end{scope}
\fill (r) circle (1.2pt);
\foreach \p/\lab in {l00/00, l01/01, l10/10, l11/11}
  \node[anchor=west, inner sep=1pt] at (\p) {$U_{\lab}$};
\node at (6.35,1.45) {$V=\sum_h U_h$};
\end{scope}

\begin{scope}[shift={(8.4,4.05)}]
\node[ptitle] at (0,5.3) {\textbf{(b)}~Product witness};
\node at (0.48,4.31) {$h_1h_2$};
\node at (6.55,4.31) {$F$};
\draw[black!35,line width=0.4pt] (0.05,4.01)--(7.00,4.01) (6.03,4.54)--(6.03,1.54);
\fill[lbIdeal!10,rounded corners=1.5pt] (0.05,1.51) rectangle (7.00,1.96);
\node[text=lbIdeal] at (0.48,1.735) {OR};
\node[text=lbIdeal] at (6.55,1.735) {$1$};
\foreach \y/\a/\d in {3.75/0/0,3.25/0/1,2.75/1/0,2.25/1/1}{
  \node at (0.48,\y) {$\a\d$};
  \node[text=lbH] at (6.55,\y) {$0$};
}
\foreach \i/\bit/\choice/\col in {1/1/0/lbA,2/2/1/lbB,3/2/1/lbC,4/1/1/black,5/2/0/black}{
  \pgfmathsetmacro{\xx}{0.55+0.99*\i}
  \node[text=\col] at (\xx,4.76) {$\ell_{\i}$};
  \node[font=\scriptsize] at (\xx,4.31) {$h_{\bit}{=}\choice$};
  \foreach \y/\a/\d in {3.75/0/0,3.25/0/1,2.75/1/0,2.25/1/1}{
    \pgfmathtruncatemacro{\seen}{ifthenelse(\bit==1,\a,\d)}
    \ifnum\seen=\choice\relax
      \fill[lbH!16,rounded corners=1.4pt] (\xx-0.434,\y-0.202) rectangle (\xx+0.434,\y+0.202);
      \node[text=lbH] at (\xx,\y) {$0$};
    \else
      \fill[black!44] (\xx,\y) circle[radius=1pt];
    \fi
  }
  \node[text=lbIdeal] at (\xx,1.735) {$1$};
}
\node at (3.52,1.10) {$\textcolor{lbH}{F(\sum_h T_h)=0},\quad
  \textcolor{lbIdeal}{F(T_{\mathrm{ideal}})=1}\quad\Longrightarrow\quad \epsilon(V)\ge 2^{-N}$};
\end{scope}

\begin{scope}[shift={(0,-0.18)}]
\node[ptitle] at (0,4.68) {\textbf{(c)}~Light cones and background};

\definecolor{lbMid}{RGB}{101,82,129}
\def\wA{3.62}\def\wB{3.26}
\def\wM{2.81}\def\wN{2.45}\def\wC{2.09}
\def\wD{1.64}\def\wE{1.28}\def\wF{0.92}\def\wG{0.56}\def\wH{0.20}
\def\Hi{3.04}\def\Lo{1.865}
\def\layer{6.50}

\foreach \yy in {\Hi,\Lo}{
  \draw[black!29,densely dashed,line width=.37pt] (0.40,\yy)--(6.72,\yy);
}
\draw[black!60,-{Stealth[length=3.3pt]},line width=.4pt] (0.40,3.85)--(0.40,-0.11);
\foreach \yy/\lab in {\Hi/T,\Lo/U}
  \node[inner sep=0pt,font=\scriptsize] at (0.16,\yy) {$\lab$};
\node[font=\scriptsize,anchor=north,inner sep=1pt] at (0.54,-0.14) {arity};
\foreach \y/\len in {3.55/0.89,3.16/1.09}
  \fill[lbA!40] (0.4,\y) rectangle ++({.56*\len},0.18);
\fill[lbMid!50] (0.4,2.03) rectangle ++({.56*0.11},0.84);
\foreach \y/\len in {1.625/0.78,1.315/1.12,1.005/0.67,0.695/0.93,0.385/0.7,0.075/1.03}
  \fill[lbH!37] (0.4,\y) rectangle ++({.56*\len},0.15);
\begin{scope}[font=\scriptsize,inner sep=0pt]
  \node[text=lbA] at (1.78,3.44) {absorb};
  \node[text=lbMid] at (1.54,2.63) {low mass};
  \node[text=lbMid] at (1.54,2.27) {discard};
  \node[text=lbH] at (1.78,0.81) {expand};
\end{scope}

\begin{scope}[xshift=-1.576cm,x=1.20cm]
\fill[lbA!16,rounded corners=1.5pt]
  (4.04,\wA+0.13)--(7.88,\wA+0.13)--(7.88,\wB-0.13)--(6.28,\wB-0.13)
  --(6.28,\wA-0.13)--(4.04,\wA-0.13)--cycle;
\fill[lbMid!17,rounded corners=1pt] (4.04,\wM-0.13) rectangle (6.52,\wM+0.13);
\fill[lbB!18,rounded corners=1.5pt]
  (4.04,\wD+0.13)--(7.88,\wD+0.13)--(7.88,\wE-0.13)--(4.78,\wE-0.13)
  --(4.78,\wD-0.13)--(4.04,\wD-0.13)--cycle;
\fill[lbC!16,rounded corners=1.5pt]
  (4.04,\wF+0.13)--(7.88,\wF+0.13)--(7.88,\wG-0.13)--(7.18,\wG-0.13)
  --(7.18,\wF-0.13)--(4.04,\wF-0.13)--cycle;
\foreach \y in {\wA,\wD,\wE,\wF,\wH} \draw[wire] (4.04,\y)--(7.88,\y);
\foreach \y in {\wM,\wN,\wC} \draw[bgwire] (4.04,\y)--(7.88,\y);
\draw[lbMid,wire] (4.04,\wM)--(\layer,\wM);
\draw[bgwire] (4.04,\wG)--(7.18,\wG) (4.04,\wB)--(6.28,\wB);
\draw[wire] (7.18,\wG)--(7.88,\wG) (6.28,\wB)--(7.88,\wB);
\foreach \y/\lab in {\wA/x_1,\wB/0,\wN/0,\wC/0,\wD/x_2,\wE/0,\wF/x_3,\wG/0,\wH/b}
  \node[anchor=east,inner sep=0pt] at (3.90,\y) {$\lab$};
\node[anchor=east,inner sep=0pt,text=lbMid] at (3.90,\wM) {$x_j$};

\foreach \y in {\wC,\wG}
  \node[gate,draw=black!55,text=black!55,inner sep=0.3pt,minimum height=7pt,minimum width=8pt] at (4.42,\y) {$H$};
\draw[bgwire] (5,\wG)--(5,\wH);
\begin{scope}[black!50]
\pic at (5,\wG) {ctrl}; \pic at (5,\wH) {targ};
\end{scope}
\draw[wire] (5,\wD)--(5,\wE); \pic at (5,\wD) {ctrl}; \pic at (5,\wE) {targ};
\node[gate] at (5,\wF) {$u$};
\begin{scope}[lbH]
\draw[wire,dashed] (5.68,\wA)--(5.68,\wH);
\pic at (5.68,\wC) {ctrl};
\foreach \y in {\wA,\wG,\wH} \pic at (5.68,\y) {targ};
\node[font=\scriptsize] at (5.68,-0.13) {$h_1$};
\end{scope}

\node[font=\scriptsize,inner sep=0pt] at (\layer,4.025) {one layer};
\foreach \y/\z/\col in {3.04/3.84/lbA,1.865/3.04/lbMid,-0.02/1.49/lbH}{
  \draw[draw=\col!70,line width=.5pt,rounded corners=1.3pt] (6.23,\y+0.04) rectangle (6.77,\z-0.04);
}
\begin{scope}[lbA]
\draw[wire] (\layer,\wA)--(\layer,\wB);
\pic at (\layer,\wA) {ctrl}; \pic at (\layer,\wB) {targ};
\end{scope}
\begin{scope}[lbMid]
\draw[wire] (\layer,\wM)--(\layer,\wC);
\pic at (\layer,\wC) {ctrl};
\foreach \y in {\wM,\wN} \pic at (\layer,\y) {targ};
\end{scope}
\begin{scope}[lbH]
\draw[wire,dashed] (\layer,\wE)--(\layer,\wH);
\pic at (\layer,\wG) {ctrl};
\foreach \y in {\wE,\wF,\wH} \pic at (\layer,\y) {targ};
\node[font=\scriptsize] at (\layer,-0.13) {$h_2$};
\end{scope}
\draw[wire] (7.42,\wD)--(7.42,\wE); \pic at (7.42,\wE) {ctrl}; \pic at (7.42,\wD) {targ};
\draw[wire] (7.42,\wF)--(7.42,\wG); \pic at (7.42,\wF) {ctrl}; \pic at (7.42,\wG) {targ};

\end{scope}

\draw[-{Stealth[length=5pt]},line width=.7pt] (8.07,1.90)--(8.99,1.90)
  node[midway,above=1pt,font=\scriptsize] {fix $h$};
\foreach \y/\z/\col/\i/\j in {3.62/3.26/lbA/1/1,1.64/1.28/lbB/2/2,0.92/0.56/lbC/3/2}{
  \fill[\col!16] (11.06,\y)--(11.4,\y+0.13)--(15.4,\y+0.13)
   --(15.4,\z-0.13)--(12.08,\z-0.13)--cycle;
  \node[text=\col] at (13.86,{(\y+\z)/2}) {$A_{\i}(h_{\j})$};
}
\draw[black!45,line width=1.2pt] (9.94,\wC)--(9.94,\wG);
\foreach \y in {\wM,\wN,\wC} \draw[bgwire] (9.17,\y)--(15.4,\y);
\foreach \y in {\wA,\wB,\wG,\wH} \draw[wire] (9.17,\y)--(15.4,\y);
\foreach \y in {\wD,\wE,\wF}{
  \draw[white,line width=3pt] (9.72,\y)--(10.16,\y);
  \draw[wire] (9.17,\y)--(15.4,\y);
}
\begin{scope}[draw=black!55,fill=black!12,line width=.5pt]
\filldraw (9.45,\wM+0.14) rectangle (10.43,\wC-0.14);
\filldraw (9.45,\wG+0.16) rectangle (10.43,\wH-0.16);
\end{scope}
\node at (9.94,\wN) {$B_h$};
\node at (12.38,-0.29) {$U_h=\bigl(\bigotimes_i A_i(h)\bigr)\,B_h$};
\end{scope}
\end{tikzpicture}%
\endgroup%
\caption{\textbf{Overview of the lower-bound proof.}
\textbf{(a)}~Expanding each large fanout into a control projector and local target flips splits the circuit into histories $V=\sum_h U_h$ (shown for two expanded fanouts $h_1,h_2$).
\textbf{(b)}~Product witness schematic (for single-label columns): each column chooses a local functional $\ell_i$ that annihilates one history value (shaded zeros) while evaluating to $1$ on ideal $\OR$; dots are unconstrained. Covering every history row gives a product witness $F$ that annihilates the coherent sum while preserving the ideal branch.
\textbf{(c)}~Arity-gap selection in one layer between cutoffs $T$ and $U$ (left): small gates ($<T$, blue) are absorbed into color-matched light cones avoiding answer wire $b$, cones meeting low-mass middle gates ($[T,U)$, purple) are discarded, and large fanouts ($\ge U$, red) are expanded. Fixing a history $h$ (right) factors $U_h$ into disjoint local unitaries $A_i(h)$ acting after an entangled background $B_h$.}
\label{fig:lower-overview}
\end{figure}
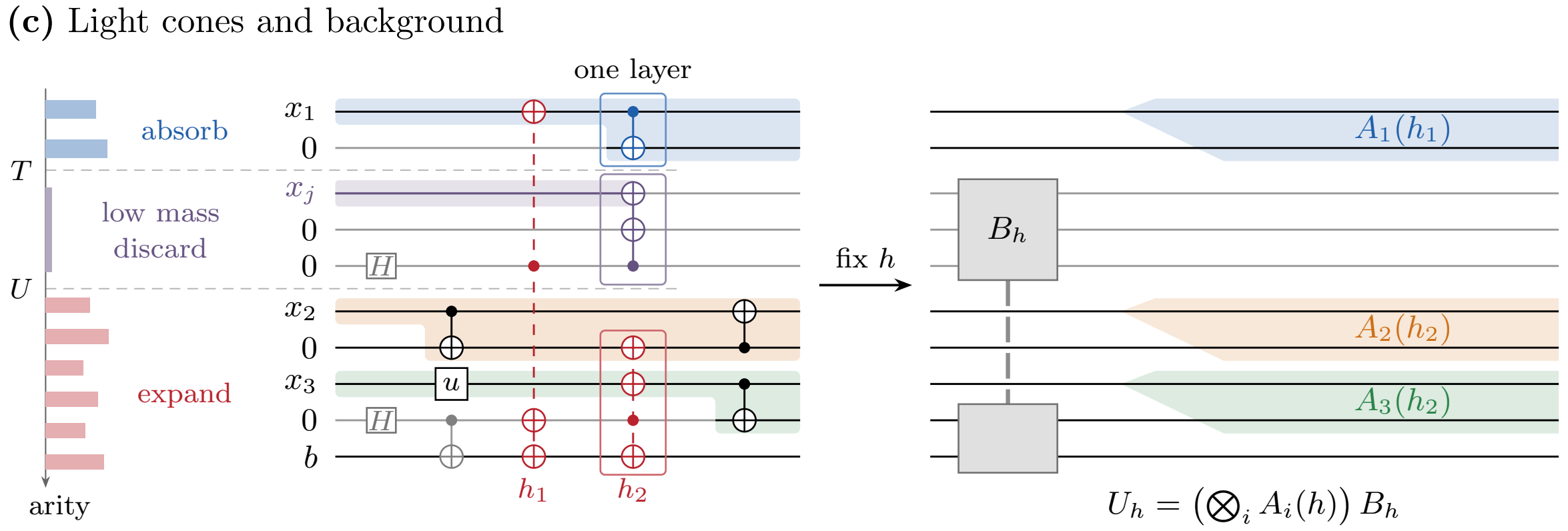

Our lower bound generalizes the standard light-cone argument to constant-depth circuits with unbounded fanout (Fig.~\ref{fig:lower-overview}). In a standard light-cone argument, a shallow bounded-arity circuit factors into disjoint local evolutions on many inputs that cannot reach the output wire, which immediately separates it from a global function such as $\OR_n$. Extending this local-versus-global separation to circuits with unbounded fanout encounters three successive obstacles: global coupling from fanouts, exponential growth and interference across fanout histories, and arbitrary entanglement in auxiliary qubits. We address these obstacles in four steps.

\paragraph{Step 1: Recovering locality through fanout histories.}
Ordinary light-cone arguments fail because a single fanout gate can couple one control wire to arbitrarily many target wires in one layer. The starting point is the two-term expansion of a fanout gate $F_{c,T}$ with control wire $c$ and target set $T$,
\begin{equation*}
 F_{c,T} = \ket{0}\bra{0}_c \otimes I_T + \ket{1}\bra{1}_c \otimes \bigotimes_{j\in T} X_j.
\end{equation*}
Within each term, indexed by a binary \emph{history label} $h\in\{0,1\}$, the fanout acts as a product of single-qubit operators: a local unitary $X_j^h$ on every target wire $j\in T$, and a projector $\ket{h}\bra{h}_c$ on the control wire $c$. This expansion into sums of product operators is reminiscent of prior work in $\mathrm{QAC}^0$ lower bounds, but here is applied to the fanout gate~\cite{fang2006quantum,rosenthal2021bounds,openai2026product,gao2026simplified}. Expanding all sufficiently large fanouts expresses the circuit as a coherent sum of history operators, within each of which a form of locality is restored. The difficulty is that expanding $q$ fanouts creates up to $2^q$ histories, and interference among these exponentially many branches can restore global dependencies across the inputs, as demonstrated by our approximate upper bounds.

\paragraph{Step 2: Finding many disjoint light cones with few history dependencies.}
To prevent interference across histories from simulating exact $\OR_n$, we exploit the linear total arity assumption through a depth induction (Lemma~\ref{lower:selection}). At each layer, partitioning gate arities into disjoint intervals $[T_j, U_j)$ and selecting an interval $[T,U)$ of small total arity mass separates the layer's gates into three regimes:
\begin{itemize}[leftmargin=1.5em,itemsep=0.25em]
\item \emph{Middle-arity gates} (arity in $[T,U)$) touch few active blocks; we discard every block meeting them.
\item \emph{Large gates} (arity at least $U\ge 3$) are necessarily fanouts, and there are only a limited number of them. We discard any block containing one of their control wires, keeping all non-unitary control projectors outside active blocks, and expand every large fanout into its two history terms.
\item \emph{Small gates} (arity below $T$) induce a bounded-degree conflict graph on the remaining blocks. Taking a greedy independent set ensures that each small gate meets at most one surviving block, which absorbs that gate's support.
\end{itemize}
Because every choice depends solely on circuit wiring (including fanout control and target roles) and fixed orderings, the resulting active input set $I$ of size $N = \Omega(n)$ and pairwise disjoint blocks $(S_i)_{i\in I}$ avoid the distinguished answer wire and apply simultaneously to every history $h\in\{0,1\}^q$.

Crucially, in the depth-$d$ induction, calibrating each cutoff $U_j$ against the recursive constants at depth $d-1$ balances three quantities simultaneously: the number $N$ of surviving blocks, the total number $q$ of expanded fanouts across all layers, and an upper bound $s$ on the number of history bits affecting any single block, achieving $q \le N 2^{-s}$. Furthermore, when a block absorbs a new wire from a small gate, all earlier operations on that wire (including previous control projectors and arbitrary entanglement with discarded blocks) remain in an unrestricted background operator $B_h$ acting as the identity on the active original inputs (Lemma~\ref{lower:background}). Every history operator thus factors as
\begin{equation*}
 U_h = \left(\bigotimes_{i\in I} A_i(h)\right) B_h,
\end{equation*}
where each $A_i(h)$ is unitary on $S_i$ and depends on at most $s$ history bits. In this factorization, each block $S_i$ plays the role of the forward light cone of active input $i$, and $A_i(h)$ is the local unitary evolution inside that light cone conditioned on history $h$, while $B_h$ holds all earlier background operations outside the cones together with the control projectors of expanded fanouts. Accommodating arbitrary auxiliary entanglement in $B_h$ is an essential distinction from a straightforward product-state factorization.

\paragraph{Step 3: Constructing a common witness against all histories.}
Write $H_{S_i} = \mathbb{C}^2 \otimes E_i$ for the Hilbert space of block $S_i$ (with $\mathbb{C}^2$ carrying active original input qubit $i$ and $E_i$ the auxiliary wires in $S_i$), and let $H_R$ denote the Hilbert space of all remaining wires outside $\bigcup_{i\in I} S_i$, including the answer wire. Fixing the discarded inputs to zero and projecting the answer wire onto $\ket{0}$ yields a linear map $T = \sum_h T_h$ from the $N$ active input qubits to $(\bigotimes_{i=1}^N H_{S_i}) \otimes H_R$. For the ideal clean $\OR_n$ oracle, the corresponding zero-answer branch is a product of local rank-one maps, $T_{\mathrm{ideal}} = (\bigotimes_{i=1}^N \ket{0_{S_i}}\bra{0}) \otimes \ket{0_R}$. Within each circuit history $h$, the local unitary evolution $\bigotimes_{i=1}^N A_i(h)$ acting on any (possibly entangled) background state produced by $B_h$ yields a map $T_h$ in $(\bigotimes_{i=1}^N W_{A_i(h)}) \otimes H_R$, where $W_A = \{A(I_2\otimes\ket{v}) : v\in E_i\}$ is the linear subspace of scaled isometries associated with a local unitary $A$ on $\mathbb{C}^2\otimes E_i$.

Lemma~\ref{lower:annihilator} constructs, for each local unitary $A$ and rank-one target $\ket{k}\bra{0}$ (with unit vector $\ket{k}$), a bounded complex-linear functional $\ell$ (with norm independent of the auxiliary dimension) satisfying $\ell(W_A)=\{0\}$ and $\ell(\ket{k}\bra{0})=1$. At each site $i$, the local unitary $A_i(h)$ takes at most $r_i \le 2^s$ distinct values across all histories, giving at most $r_i$ corresponding local annihilators. To build a single witness independent of the history branch, we choose one of these $r_i$ local annihilators uniformly and independently at random at each site. Any fixed history $h$ survives only if every site misses the annihilator matching $A_i(h)$, which occurs with probability at most $\prod_{i=1}^N (1 - 1/r_i)$. The bound $q \le N 2^{-s}$ from Step 2 ensures $2^q \prod_{i=1}^N (1 - 1/r_i) < 1$, so some fixed choice of local annihilators forms a product functional $F$ satisfying $F(T_h) = 0$ for all histories $h$ and $F(T_{\mathrm{ideal}}) = 1$ (Lemma~\ref{lower:product-witness}). By linearity, $F(T) = \sum_h F(T_h) = 0$, separating the entire coherent sum from $\OR_n$ regardless of interference between histories.

\paragraph{Step 4: Extending the argument to approximate computation.}
Because $F$ is a product of $N$ bounded local functionals, its operator-norm bound grows at most exponentially in $N$ ($|F(M)| \le 2^N \|M\|_{\mathrm{op}}$), yielding the coherent error bound $\epsilon(V) \ge 2^{-N}$. To exclude every fixed exponential error rate $2^{-cn}$, we first restrict the circuit (of total arity at most $Cn$) to an arbitrarily small fixed fraction $m = \lfloor \alpha n \rfloor$ of the inputs, rescaling the size constant to $O(C/\alpha)$ while keeping $N \le \alpha n$ and giving $\epsilon(V) \ge 2^{-\alpha n}$ (Theorem~\ref{lower:coherent}). For a unitary Boolean evaluator $E$ with worst-case error $p(E)$ and arbitrary garbage, computing $E$, copying the answer to a fresh qubit, and applying $E^\dagger$ yields the corresponding bound $p(E) \ge 2^{-2\alpha n - 1}$ via a Hilbert--Schmidt estimate on $F$ (Theorem~\ref{lower:boolean}).

\subsubsection*{Overview of the upper-bound proofs}

Our linear-size approximate constructions combine two stages of coherent compression. First, we design a constant-depth, linear-size approximate compression of the form
\begin{equation*}
 \ket{x}\ket{0^k} \longmapsto \ket{x}\ket{\psi_x}, \qquad k = \Theta\!\left(\frac{n}{\log^{(s)} n\,\log^{(s+1)} n}\right),
\end{equation*}
for any fixed integer $s \ge 1$, such that $\ket{\psi_{0^n}} = \ket{0^k}$ and $|\langle 0^k | \psi_x \rangle| \ll 1$ for every $x \ne 0^n$, acting as a quantum analog of a locally computable small-bias generator~\cite{mossel2006on,applebaum2008on}. Second, we apply known exact constant-depth $\OR_k$ reductions, building on the weight-compression techniques of H\o yer and \v Spalek~\cite{hoyer2005quantum} and Takahashi and Tani~\cite{takahashi2016collapse}, to the compressed $k$-qubit register and uncompute. By Lemma~\ref{upper:bias-to-or}, this yields an approximately clean $\OR_n$ oracle with coherent error $2\max_{x\ne 0} |\langle 0^k | \psi_x \rangle|$, while $k = o(n/\log^{(s)} n)$ ensures that the level-$s$ exact $\OR_k$ circuit uses only $O(k\log^{(s)} k) = o(n)$ total arity and $o(n)$ fresh workspace. Below we summarize our two constructions realizing this approach.

\begin{figure}[t!]
\centering
\begingroup%
\definecolor{ubInk}{HTML}{14212C}%
\definecolor{ubBlue}{HTML}{125887}%
\definecolor{ubOrange}{HTML}{AC4A0B}%
\definecolor{ubGreen}{HTML}{006B53}%
\definecolor{ubRed}{HTML}{B62535}%
\definecolor{ubRule}{HTML}{BDC7CE}%
\begin{tikzpicture}[
  x=1pt,y=-1pt,inner sep=0pt,outer sep=0pt,line cap=round,line join=round,
  font=\footnotesize,text=ubInk,
  framebox/.style={draw=ubRule,rounded corners=4pt,line width=.55pt},
  heading/.style={font=\small\bfseries,anchor=west,text=black},
  seedlabel/.style={font=\small,minimum width=17pt,minimum height=13pt,
    rounded corners=1.6pt,draw=#1!70,fill=#1!12,text=#1,line width=.55pt},
  wire/.style={line width=.72pt,draw=#1},
  operation/.style={rounded corners=2.4pt,draw=#1,fill=#1!10,
     text=#1,line width=.7pt,minimum width=28pt,minimum height=21pt},
  inputbit/.style={circle,draw=ubInk,line width=.6pt,minimum size=7pt},
  parity/.style={draw=ubBlue,line width=.65pt,minimum size=7pt},
  phasor/.style={draw=ubOrange,line width=.95pt,-{Stealth[length=4pt,width=3.5pt]}}
]
\draw[framebox] (0,0) rectangle (464,126);
\node[heading] at (10,12) {(a) Two-stage coherent compression};
\node[anchor=east] at (454,12) {$\epsilon=2\max_{x\ne0}|a_x|$};
\draw[draw=ubBlue!62,fill=ubBlue!3,densely dashed,line width=.6pt,
      rounded corners=3pt] (57,32) rectangle (211,87);
\node[text=ubBlue,fill=white,inner xsep=4pt,font=\small] at (134,32) {$A$};
\foreach \y/\col/\inlabel/\outlabel in {43/ubBlue/x/x,71/ubInk/0^k/0^k,97/ubGreen/r/{r\oplus\mathrm{OR}_n(x)}}{
  \draw[wire=\col] (29,\y)--(376,\y);
  \node[anchor=east,text=\col] at (24,\y) {$|\inlabel\rangle$};
  \node[anchor=west,text=\col] at (391,\y) {$|\outlabel\rangle$};
}
\draw[ubRule,densely dashed,line width=.6pt] (383,34)--(383,104);
\node at (419,26) {Ideal output};
\foreach \y/\lab/\col in {43/n/ubBlue,71/k/ubInk}{
  \draw[wire=\col] (42,\y+3)--(46,\y-3);
  \node[text=\col] at (44,\y-8) {$\lab$};
}
\foreach \x in {79,189}{\node[operation=ubBlue] at (\x,71) {$H^{\otimes k}$};}
\draw[wire=ubBlue] (134,43)--(134,60.5);
\fill[ubBlue] (134,43) circle[radius=2.2pt];
\node[text=ubBlue,anchor=west] at (140,50) {$P_x$};
\begin{scope}
  \clip[rounded corners=2pt] (107,60.5) rectangle (161,81.5);
  \fill[ubBlue!12] (107,60.5) rectangle (134,81.5);
  \fill[ubOrange!13] (134,60.5) rectangle (161,81.5);
\end{scope}
\draw[ubRule,line width=.5pt] (134,60.5)--(134,81.5);
\draw[ubBlue,rounded corners=2pt,line width=.65pt] (107,60.5) rectangle (161,81.5);
\node[text=ubBlue,font=\small] at (120.5,71) {$y$};
\node[text=ubOrange,font=\small] at (147.5,71) {$z$};
\node at (232,62) {$|\psi_x\rangle$};
\draw[wire=ubGreen] (270,71)--(270,97);
\node[operation=ubGreen,minimum width=36pt] at (270,71) {$\mathrm{OR}_k$};
\draw[draw=ubGreen,fill=white,line width=.85pt] (270,97) circle[radius=4.5pt];
\draw[draw=ubGreen,line width=.85pt] (265.5,97)--(274.5,97) (270,92.5)--(270,101.5);
\draw[operation=ubBlue] (314,35) rectangle (353,81.5);
\node[text=ubBlue,font=\small] at (333.5,58) {$A^\dagger$};
\node at (232,114) {$|a_x|
  =\textcolor{ubBlue}{\mathbf{1}\{\text{all checks even}\}}\ \times\
   \textcolor{ubOrange}{\prod_j\cos\!\left(\frac{\pi w_j}{2b}\right)}$};

\begin{scope}[shift={(0,135)}]
\draw[framebox] (0,0) rectangle (227,121);
\node[heading] at (10,13) {(b)};
\node[seedlabel=ubBlue] at (38,13) {$y$};
\node[heading,text=ubBlue] at (52,13) {Sparse parity checks};
\node[anchor=east] at (18,43) {$x$};
\node[anchor=east,text=ubBlue] at (18,83) {$y$};
\def\ubedges{1/1,1/2,1/3,2/1,2/4,2/6,3/1,3/4,3/5,4/2,4/4,4/6,5/2,5/3,5/5,6/3,6/5,6/6}
\def\ubbit#1#2#3#4#5#6{\ifcase\i\relax 0\or#1\or#2\or#3\or#4\or#5\or#6\fi}
\foreach \ox/\support/\title/\result in {
  30/110000/{Odd checks}/{$a_x=0$},
  135/101101/{All checks even}/{$x\ne 0\ \Rightarrow\ |x|\ge t$}}{
  \begin{scope}[shift={(\ox,0)}]
  \node at (37.5,29) {\title};
  \foreach \i in {1,...,6}{
     \coordinate (bit\i) at ({15*(\i-1)},43);
     \coordinate (check\i) at ({15*(\i-1)},83);
     \expandafter\xdef\csname ubParity\i\endcsname{0}
  }
  \foreach \active in {0,1}{
    \foreach \i/\j in \ubedges{
      \edef\selected{\expandafter\ubbit\support}
      \ifnum\selected=\active\relax
        \ifnum\active=0
          \draw[black!19,line width=.48pt] (bit\i)--(check\j);
        \else
          \draw[ubInk!90,line width=.7pt] (bit\i)--(check\j);
          \expandafter\xdef\csname ubParity\j\endcsname{\number\numexpr1-\csname ubParity\j\endcsname\relax}
        \fi
      \fi
    }
  }
  \foreach \i in {1,...,6}{
    \edef\selected{\expandafter\ubbit\support}
    \ifnum\selected=1
      \node[inputbit,fill=ubInk] at (bit\i) {};
    \else
      \node[inputbit,fill=white] at (bit\i) {};
    \fi
    \ifnum\csname ubParity\i\endcsname=1
      \node[parity,fill=ubRed,draw=ubRed] at (check\i) {};
    \else
      \node[parity,fill=white] at (check\i) {};
    \fi
  }
  \node at (37.5,105) {\result};
  \end{scope}
}
\end{scope}

\begin{scope}[shift={(237,135)}]
\draw[framebox] (0,0) rectangle (227,121);
\node[heading] at (10,13) {(c)};
\node[seedlabel=ubOrange] at (38,13) {$z$};
\node[heading,text=ubOrange] at (52,13) {Block phases};
\node[anchor=east] at (216,13) {$b=4$};
\foreach \w/\x in {0/43,2/113.5,4/184}{
  \begin{scope}[shift={(\x,0)}]
    \node at (0,29) {$w=\w$};
    \foreach \j in {1,...,4}{
      \ifnum\j>\w\relax
        \draw[ubInk!55,line width=.55pt] ({8*\j-24},39) rectangle ++(8,8);
      \else
        \filldraw[ubInk,line width=.55pt] ({8*\j-24},39) rectangle ++(8,8);
      \fi
    }
    \begin{scope}[shift={(0,82)}]
      \draw[ubRule,line width=.55pt] (24,0) arc[start angle=0,end angle=180,radius=24pt];
      \draw[ubRule,line width=.5pt] (-25,0)--(25,0);
      \pgfmathsetmacro{\tx}{24*cos(45*\w)}
      \pgfmathsetmacro{\ty}{-24*sin(45*\w)}
      \ifnum\w>0
        \draw[ubOrange!65,densely dashed,line width=.65pt] (24,0)--(\tx,\ty);
        \draw[phasor] (0,0)--(24,0);
        \draw[phasor] (0,0)--(\tx,\ty);
      \fi
      \draw[ubInk,line width=1.2pt] (0,0)--({(24+\tx)/2},{\ty/2});
      \fill[ubInk] (0,0) circle[radius=1pt];
      \filldraw[draw=white,fill=ubInk,line width=.5pt] ({(24+\tx)/2},{\ty/2}) circle[radius=2.7pt];
    \end{scope}
  \end{scope}
}
\node at (113.5,105) {$|x|\ge t\quad\Longrightarrow\quad|a_x|\le e^{-\pi^2t/(8b^2)}$};
\end{scope}
\end{tikzpicture}%
\endgroup%
\input{figures/final/upper_bound_caption.tex}
\label{fig:upper-overview}
\end{figure}

\paragraph{Primary construction: sparse parities and block-weight phases.}
In our primary construction (Section~\ref{upper:section}, Fig.~\ref{fig:upper-overview}), the linear-size compression prepares a uniform superposition over two independent seed registers $y$ and $z$ (of total length $k$), applies a diagonal phase $p(x,y,z) = (-1)^{\sum_i x_i L_i(y)} \exp(i\theta \sum_j z_j w_j(x))$, and applies Hadamards to the seed. Each input bit interacts with only four seed qubits, giving total arity $14n+o(n)$ (Proposition~\ref{upper:arity-constant}) via two complementary mechanisms:
\begin{itemize}[leftmargin=1.5em,itemsep=0.25em]
\item \emph{Sparse parity tests} ($y$) act like a classical low-density parity-check (LDPC) code~\cite{gallager1962low} that detects all low-weight nonzero inputs exactly. Each input bit $x_i$ participates in three parity checks $L_i(y)$; averaging over $y$ annihilates every non-codeword and leaves only codewords of this sparse linear code, while a combinatorial graph construction ensures a large minimum distance so every nonzero codeword has Hamming weight at least $t$ (Lemma~\ref{upper:dependency}).
\item \emph{Block-weight phase tests} ($z$) suppress the all-zero amplitude for all remaining nonzero codewords. Partitioning the inputs into blocks of size at most $b$ with one probe qubit per block and setting $\theta = \pi/b$ applies phase $e^{i\pi w_j(x)/b}$ to probe $j$, where $w_j(x)$ is the Hamming weight of $x$ in block $j$ (using two parallel fanouts and single-qubit rotations), multiplying the zero-return amplitude by $\cos(\pi w_j(x)/(2b))$. Because every surviving nonzero codeword has total weight at least $t$, the joint amplitude satisfies $|\langle 0^k | \psi_x \rangle| \le \exp[-\pi^2 t/(8b^2)]$ (Proposition~\ref{upper:explicit-bias}).
\end{itemize}
In the uniform setting, a greedy deterministic construction of a bipartite graph with large girth (Lemma~\ref{upper:greedy-graph}) yields $t = \exp[\Omega(\log n/\log^{(s+1)} n)]$, proving Theorem~\ref{thm:upper}. Replacing this graph with the nonuniform three-bit linear forms of Mossel, Shpilka, and Trevisan~\cite{mossel2006on} strengthens $t$ to nearly linear in $n$ and yields the subexponential coherent error bound of Corollary~\ref{thm:nonuniform}.

\paragraph{Alternative construction: smaller arity via Bell pairs.}
To push the leading size coefficient below $10$ (Appendix~\ref{app:bell}), we replace the diagonal block-weight test with a non-Abelian local test in which each tested input bit controls a single two-target fanout acting on a parity qubit and on one half of a register of Bell pairs. Local basis changes make distinct positions act by perturbed orthogonal Pauli operators whose normalized trace bounds the zero-return amplitude. To preserve $o(n)$ fresh workspace, the check registers are borrowed from a small constant fraction of the remaining inputs using an auxiliary flag and the oracle of Theorem~\ref{thm:upper}, bringing the total arity down to $(9.5+\eta)n+o(n)$ at coherent error $\exp[-\Omega((\log n)^2)]$ (Theorem~\ref{thm:bell}).

\subsection{Related work}\label{sec:related}

\paragraph{Constant-depth quantum synthesis.}
Recent constant-depth circuit constructions address complementary resource regimes. Arbitrary $n$-qubit unitaries admit exact constant-depth implementations with unbounded fanout and exponentially many ancillas~\cite{nehoran2026all,cao2026mid}, and bounded-arity Clifford+$T$ circuits of depth $D$ can be flattened exactly to constant depth with fanout and width $\mathrm{poly}(n)\,2^{O(D^2)}$, placing depth-$O(\sqrt{\log n})$ Clifford+$T$ circuits in $\mathrm{QNC}_f^0$~\cite{folkertsma2026shallow}; both operate in superlinear-width regimes, consistent with the superlinear arity required here even for exact $\OR_n$. Constant-depth constructions of random unitaries and unitary designs~\cite{foxman2026random} approximate an ensemble of transformations under an accuracy criterion distinct from worst-case coherent oracle approximation.

\paragraph{Primitive gate sets: $\mathrm{QAC}^0$, $\mathrm{QAC}_f^0$, $\mathrm{QNC}_f^0$, and global interactions.}
Constant-depth quantum circuit complexity depends strongly on the choice of primitive multi-qubit gate. In $\mathrm{QAC}^0$~\cite{moore1999quantum,green2002counting} (unbounded multi-controlled Toffoli gates without fanout), which is motivated primarily by analogies to classical $\mathrm{AC}^0$, exact $\OR_n$ is a single primitive gate while computing parity has been the central lower-bound target: progressively stronger lower bounds~\cite{fang2006quantum,pade2020depth,rosenthal2021bounds,nadimpalli2024on,anshu2025on} recently culminated in proofs ruling out parity in $\mathrm{QAC}^0$ even with polynomially many clean ancillas~\cite{openai2026product,openai2026regular,gao2026simplified,grier2026how,gretta2026source} (see also~\cite{dong2025linear,grier2026} for linear-size $\mathrm{QAC}^0$ channels and $\mathrm{QAC}^0$ given many copies of the input). In parallel, an extensive line of work has studied constant-depth circuits with unbounded fanout ($\mathrm{QNC}_f^0$ and $\mathrm{QAC}_f^0$)~\cite{moore1999quantum,green2002counting}, establishing powerful constructions for arithmetic, threshold functions, unitary designs and pseudorandom unitaries, circuit flattening, and arbitrary unitary synthesis~\cite{hoyer2005quantum,takahashi2016collapse,foxman2026random,nehoran2026all,folkertsma2026shallow}. From a physical standpoint, granting fanout alone ($\mathrm{QNC}_f^0$) is more natural than granting primitive unbounded Toffolis ($\mathrm{QAC}^0$ or $\mathrm{QAC}_f^0$): unbounded fanout can be implemented in constant depth via mid-circuit measurement and classical feedforward~\cite{pham2012d,piroli2021quantum,baumer2023efficient,baumer2024measurement,buhrman2024state} or joint Pauli measurements in lattice surgery~\cite{fowler2018low,litinski2019game}, whereas large multi-controlled Toffoli gates are difficult to realize directly in hardware. Although $\mathrm{QNC}_f^0 = \mathrm{QAC}_f^0$ at polynomial size~\cite{takahashi2016collapse}, our lower bound shows that this equivalence breaks down at linear arity for exact and exponentially accurate $\OR_n$, while superpolynomial approximation recovers linear arity. Similarly, global tunable gates, which apply commuting two-qubit phase gates with independently chosen angles to every qubit pair, implement exact $\OR_n$ with linear arity using four global gates and fewer than $2n$ ancillas~\cite{bravyi2022constant}. Polynomial-size equivalences between constant-depth circuit models therefore do not carry over to linear size.

\paragraph{Classical sparse circuits and small-bias generators.}
Our lower-bound selection lemma parallels classical restriction arguments for sparse-edge circuits, which underlie size--depth lower bounds for threshold circuits~\cite{impagliazzo1997size}; in the quantum setting, the restriction must additionally control coherent fanout histories and arbitrary entanglement in the auxiliary background. On the upper-bound side, our reductions connect to locally computable small-bias generators in $\mathrm{NC}^0$~\cite{mossel2006on,applebaum2008on}, replacing nonlinear Boolean predicates with quantum complex-phase and Bell-pair tests.

\paragraph{Organization.}
Section~\ref{sec:model} formalizes the circuit model and error metrics and states our main theorems. Section~\ref{lower:section} proves the lower bound (Theorem~\ref{thm:lower}). Section~\ref{upper:section} presents the parity and block-weight constructions (Theorem~\ref{thm:upper} and Corollary~\ref{thm:nonuniform}). Section~\ref{sec:discussion} concludes with spacetime implications and open problems. Appendix~\ref{app:bell} establishes the smaller-arity Bell-pair construction (Theorem~\ref{thm:bell}), and Appendix~\ref{app:ackermann} extracts the explicit inverse-Ackermann lower-bound rates from Section~\ref{lower:section}.

\section{Acknowledgements and Statement on AI use}
The author thanks Henry Yuen for helpful discussions and motivating the author's interest in constant depth quantum circuits. The arguments in this paper were provided by GPT-6 Astra Pro. An initial conversation on Oct. 27 made limited progress, and then the author was notified on Oct. 30 by OpenAI's Dot agent that it had achieved the exact lower bound. GPT-6 Astra Ultra was then used to understand and derive the approximate circuit results. The author reviewed the arguments and full text in December and substantially rewrote the introduction and discussion based on his conceptual understanding with the help of GPT-6.3 Astra and Gemini-4 Neon. Machine-checked Lean~4 formalizations of Theorem~\ref{thm:lower} and of the operator-level error guarantees and resource budgets for Theorems~\ref{thm:upper} and~\ref{thm:bell} are available at \url{https://github.com/zphy/wide-or-lean}~\cite{zhou2026lean}. The author takes full responsibility for the results.

\section{Circuit model and main results}\label{sec:model}

\subsection{Circuit model and accuracy measures}

We work in the constant-depth circuit model with unbounded fanout corresponding to the complexity class $\mathrm{QNC}_f^0$~\cite{moore1999quantum,hoyer2005quantum} (which is equivalent to $\mathrm{QAC}_f^0$~\cite{moore1999quantum,green2002counting} at polynomial size~\cite{takahashi2016collapse}), and study its fine-grained size complexity. Specifically, we consider quantum circuits acting on an $n$-qubit input register $X$, a single answer qubit $b$, and a workspace register $W$ of $w$ qubits initialized to $\ket{0^w}$. The permitted elementary gates are arbitrary one-qubit unitaries, CNOT, and unbounded fanout,
\begin{equation}
 F_{c,T}=\ket0\!\bra0_c\otimes I_T+
 \ket1\!\bra1_c\otimes\bigotimes_{j\in T}X_j,
\end{equation}
where the control qubit $c$ is disjoint from the target set $T$. A circuit is organized into layers, each consisting of elementary gates with pairwise disjoint supports. The \emph{depth} $D$ is the number of layers, and the \emph{size} $S$ is the sum of the arities of all elementary gates in the circuit; in particular, a fanout with $r-1$ targets contributes $r$ to $S$. No geometric locality restriction is placed on gate supports. Because any unitary on a constant number of qubits decomposes exactly into one-qubit and CNOT gates of constant size, our lower bounds extend directly to arbitrary gate sets of bounded arity (together with unbounded fanout) up to modified constants; conversely, our upper bounds transfer to any bounded-arity gate set that implements or synthesizes the required gates at constant cost. Our lower bounds impose no uniformity condition and place no a priori restriction on the number of workspace qubits $w$.

Total gate arity is closely linked to active qubit count and spacetime volume. Let $Q$ be the number of wires touched by at least one gate of a depth-$D$ circuit. Each active wire contributes at least one unit of arity across the circuit, and each layer contributes at most $Q$, so
\begin{equation}\label{eq:size-width}
 Q \le S \le QD.
\end{equation}
At fixed depth $D$, superlinear size $S = \omega(n)$, superlinear active qubit count $Q = \omega(n)$, and superlinear spacetime volume $QD = \omega(n)$ are therefore equivalent conditions.

Define the ideal reversible $\OR_n$ oracle by
\begin{equation}
 U_{\OR_n}\ket{x,b}=\ket{x,b\oplus\OR_n(x)},
\end{equation}
where $\OR_n(x)=1$ if and only if $x\ne 0^n$. Up to single-qubit $X$ conjugations on the inputs and answer qubit (which can be tracked as Pauli frames in software or implemented in one layer of single-qubit gates), $U_{\OR_n}$ is equivalent to the $n$-control Toffoli gate on $n+1$ qubits; our explicit leading arity coefficients below are stated for $U_{\OR_n}$. Let $J_0:\mathcal H_X\otimes\mathcal H_b\to \mathcal H_X\otimes\mathcal H_b\otimes\mathcal H_W$ denote the isometric embedding that appends the initialized workspace $\ket{0^w}$. For a circuit unitary $V$, we define its \emph{coherent error} by
\begin{equation}\label{eq:coherent-error}
 \epsilon(V)=\left\|VJ_0-J_0U_{\OR_n}\right\|_{\mathrm{op}}.
\end{equation}
This operator norm includes the workspace register in the comparison and is invariant under tensoring with an untouched reference system. In particular, $\epsilon(V)=0$ corresponds to an exact clean implementation of the oracle on initialized workspace, whereas a positive bound permits a small deviation of the final workspace from $\ket{0^w}$.

We also consider a unitary \emph{Boolean evaluator} $E$ with a designated answer wire initially in $\ket{0}$, whose \emph{worst-case Boolean error} is
\begin{equation}\label{eq:boolean-error}
 p(E)=\max_{x\in\{0,1\}^n}
 \Pr[b_{\mathrm{out}}\ne\OR_n(x)\mid x],
\end{equation}
where $b_{\mathrm{out}}$ is the computational-basis measurement outcome on the answer wire of $E\ket{x,0,0^w}$. The final state of the input and workspace registers after evaluation may be arbitrary, and all circuit operations prior to reading $b_{\mathrm{out}}$ are unitary.

For our uniform upper bounds, \emph{polynomial-time uniformity} means that a deterministic classical algorithm, given $1^n$, outputs a complete circuit description, including layer assignments and symbolic phase exponents, in time polynomial in $n$. Fixed structural parameters (such as the iteration count $s$ or exponent $a$ below) are hardwired into the algorithm. This definition allows a countable family of exactly specified one-qubit gates; compiling the $\Theta(n)$ rotations $Z(\pm\pi/2^j)$ into a fixed finite universal gate set such as Clifford+$T$ to precision $n^{-\omega(1)}$ naively adds an $\omega(\log n)$ gate factor per rotation, though in Theorem~\ref{thm:upper} all $n$ data qubits share the same rotation angle (Section~\ref{sec:discussion}). For readability, each technical section uses local notation tailored to its proof (for example, $s,t,B$ denote label-dependence and block-size parameters in Section~\ref{lower:section}, whereas $s$ is the iterated-logarithm level and $t$ the code distance in Section~\ref{upper:section}).

\subsection{Main theorems}

Our first main theorem rules out constant-depth, linear-size circuits for exact $\OR_n$ and for any approximation achieving exponential accuracy in $n$.

\begin{theorem}[Accuracy obstruction at linear size]\label{thm:lower}
Fix a depth $D$ and a constant $C>0$. For every $\alpha\in(0,1]$, there is $n_0(D,C,\alpha)$ such that every circuit $V$ on $n\ge n_0$ inputs with depth at most $D$ and size at most $Cn$ satisfies
\begin{equation}\label{eq:headline-lower}
 \epsilon(V)\ge 2^{-\alpha n}.
\end{equation}
There is also a threshold, with the same allowed parameter dependence, such that every unitary Boolean evaluator $E$ with these resource bounds satisfies
\begin{equation}\label{eq:headline-boolean}
 p(E)\ge 2^{-2\alpha n-1}.
\end{equation}
Consequently, exact clean OR and exact unitary Boolean evaluation require size $\omega(n)$ (and hence $\omega(n)$ workspace qubits) at every fixed depth. Constant-depth, linear-size families cannot achieve either error notion with error at most $2^{-cn}$ for a fixed $c>0$ and all sufficiently large $n$.
\end{theorem}

Section~\ref{lower:section} proves Theorem~\ref{thm:lower} (specifically, Theorems~\ref{lower:coherent} and~\ref{lower:boolean} and Corollary~\ref{lower:exact} in Section~\ref{lower:subsec-bounds}); Corollary~\ref{lower:mixed} extends the same exponential obstruction to classical mixtures of fixed-depth, linear-size (or expected linear-size) unitary evaluators. Equivalently, every fixed-depth, linear-size circuit family satisfies $-\log\epsilon(V)=o(n)$, nearly matching the $\exp[-\Omega(n/L_s(n)^5)]$ error bound of Corollary~\ref{thm:nonuniform}. Moreover, because Lemma~\ref{lower:selection} only charges gates of arity at least $3$ (and Theorem~\ref{lower:boolean} adds only a single CNOT), the same error lower bounds hold when bounding only the total arity of wide fanouts (arity at least $3$, or at least $k+1$ with unlimited free $k$-qubit gates) by $Cn$; bounding total arity $S$ additionally yields the active-width and spacetime-volume lower bounds via Eq.~\eqref{eq:size-width}. Tracking the explicit recurrence of Lemma~\ref{lower:selection} (Appendix~\ref{app:ackermann}, Lemma~\ref{ack:bound} and Corollary~\ref{ack:rate}) produces finite thresholds $n_0(D,C,\alpha)$ growing as a depth-dependent Ackermann hierarchy: for exact clean $\OR_n$, $n_0(1,C,1)=C^{O(C)}$ at depth $1$, a tower of height $O(C)$ at depth $2$ (inverting to $S(n)=\Omega(n\log^* n)$), and an explicit inverse-Ackermann-type superlinear rate at every fixed depth $D$, paralleling classical bounded-depth wire lower bounds~\cite{chandra1985unbounded,dolev1983superconcentrators,pudlak1994communication,gal2013tight}. Note that a lower bound of the form $\Omega(n\log^{(c)}n)$ with fixed $c$ cannot hold uniformly across all fixed depths, since exact $\OR_n$ admits size $O(n\log^{(c+1)}n)$ at a constant depth depending on $c$~\cite{takahashi2016collapse}.

For our upper bounds, write $L_s(n)=\log^{(s)}n$ for $s$ iterations of the natural logarithm, defined for sufficiently large $n$. Every iteration count below is fixed independently of $n$.

\begin{theorem}[Uniform linear-size approximation]\label{thm:upper}
For every fixed positive integer $s$, there is a deterministic polynomial-time uniform family of quantum circuits with depth $O(1)$, total arity at most $14n+o(n)$, and $o(n)$ workspace qubits, whose coherent OR error satisfies
\begin{equation}\label{eq:headline-uniform}
 \epsilon_n\le
 \exp\!\left[-\exp\!\left(\Omega\!\left(
 \frac{\log n}{L_{s+1}(n)}\right)\right)\right]
 \qquad(n\to\infty).
\end{equation}
For every fixed positive integer $a$, an explicit finite-input modification gives $\epsilon_n\le n^{-a}$ for every $n\ge1$. The depth and the constants in the resource and error bounds may depend on $s$ and $a$. The one-qubit gates can be chosen from $H$ and $Z(\pm\pi/2^j)$, with $j=O(\log(n+1))$, where $Z(\theta)=\operatorname{diag}(1,e^{i\theta})$.
\end{theorem}

\begin{corollary}[Nonuniform subexponential accuracy]\label{thm:nonuniform}
For every fixed positive integer $s$, there are nonuniform constant-depth circuits of total arity at most $14n+o(n)$ and $o(n)$ workspace qubits with coherent OR error
\begin{equation}\label{eq:headline-nonuniform}
 \epsilon_n\le\exp[-\Omega(n/L_s(n)^5)].
\end{equation}
The depth and all implied constants may depend on $s$.
\end{corollary}

Section~\ref{upper:section} proves Theorem~\ref{thm:upper} and Corollary~\ref{thm:nonuniform}, combining sparse parity checks and block-weight phases with an exact seed-OR from Takahashi and Tani~\cite{takahashi2016collapse}. The nonuniform bound in Corollary~\ref{thm:nonuniform} uses the sparse three-bit linear forms of Mossel, Shpilka, and Trevisan~\cite{mossel2006on}, and Proposition~\ref{upper:arity-constant} establishes the arity bound.

\begin{theorem}[Smaller arity using Bell pairs]\label{thm:bell}
For every fixed integer $h\ge2$, there is a polynomial-time uniform family with $o(n)$ fresh workspace, coherent error $\epsilon_n\le \exp[-\Omega_h((\log n)^2)]$, and total arity $S(n)\le C(h)n+o(n)$, where
\begin{equation}
 C(h)=\frac{19}{2}+\frac{176h+73}{4h^2+4h+2}.
 \label{eq:bell-coefficient}
\end{equation}
In the arbitrary one-qubit gate model, the family has depth at most $20h^2+4h+154$. In particular, every fixed coefficient $9.5+\eta$ with $\eta>0$ is attainable with depth $O(1+\eta^{-2})$.
\end{theorem}

Appendix~\ref{app:bell} proves Theorem~\ref{thm:bell}. At $s=1$, the $14n+o(n)$ construction of Theorem~\ref{thm:upper} admits an explicit $46$-layer schedule in the arbitrary one-qubit gate model while achieving the stronger error bound in Eq.~\eqref{eq:headline-uniform}. Both constructions and their schedule layer counts are asymptotic guarantees whose proven girth-based error bounds become nontrivial only at very large $n$, so finite-size implementations require dedicated parameter optimization (Section~\ref{sec:discussion}).

\numberwithin{theorem}{section}
\section{A lower bound from local annihilators}
\label{lower:section}

We prove Theorem~\ref{thm:lower} in the \hyperref[sec:model]{circuit model} of Section~\ref{sec:model} with arbitrary one-qubit gates, CNOTs, fanouts, and any finite number of zero-initialized auxiliary qubits; all constants are independent of auxiliary qubit count and gate angles. The proof formalizes the generalized light-cone argument of Section~\ref{sec:overview}, combining fanout expansions into sums of product operators~\cite{fang2006quantum,rosenthal2021bounds,openai2026product,gao2026simplified} with sparse-circuit input restrictions~\cite{impagliazzo1997size}.

Expanding large fanouts turns a circuit into a coherent sum of exponentially many light-cone histories whose interference can approximate $\OR_n$. To overcome arbitrary interference and background entanglement across histories, Section~\ref{lower:subsec-annihilators} builds a single linear product witness that vanishes on every history subspace while evaluating to one on a rank-one target (Lemmas~\ref{lower:annihilator} and~\ref{lower:product-witness}). Section~\ref{lower:subsec-cut} introduces an admissible-cut invariant that keeps prior operations and control projectors in an unrestricted background $B_h$, placing every history into this local subspace form (Lemma~\ref{lower:background}). Section~\ref{lower:subsec-selection} uses an arity-gap depth induction to keep surviving light cones disjoint while bounding the total number of expanded fanouts (Lemma~\ref{lower:selection}). Section~\ref{lower:subsec-witness} applies the witness to the zero-answer branch, and Section~\ref{lower:subsec-bounds} pre-restricts to an $\alpha$-fraction of inputs to complete Theorem~\ref{thm:lower} for coherent oracles and Boolean evaluators (Theorems~\ref{lower:coherent} and~\ref{lower:boolean}, Corollary~\ref{lower:exact}).

\subsection{Local annihilators and a common product witness}
\label{lower:subsec-annihilators}

We build the separating witness in two steps: Lemma~\ref{lower:annihilator}
first separates a single local unitary evolution (with arbitrary auxiliary
inputs) from a rank-one target at one site, and
Lemma~\ref{lower:product-witness} then combines these local annihilators
into one linear product witness that vanishes on every history in a
coherent sum simultaneously, defeating arbitrary interference across
branches.
In the circuit factorization below, each surviving block has Hilbert space
$H=\mathbb C^2\otimes E$, where $\mathbb C^2$ carries one active input
qubit and $E$ carries the auxiliary wires absorbed into its block.
For a finite-dimensional Hilbert space $E$ and a unitary $A$ on
$H=\mathbb C^2\otimes E$, define
\begin{equation}
 W_A=\{A(I_2\otimes |v\rangle):v\in E\}
 \subseteq\operatorname{Hom}(\mathbb C^2,H).
 \label{lower:local-space}
\end{equation}
Here $I_2\otimes |v\rangle$ denotes the map
$|z\rangle\mapsto |z\rangle\otimes |v\rangle$. We equip this space of
maps with the Hilbert--Schmidt inner product
$\langle L,M\rangle=\operatorname{tr}(L^\dagger M)$.
Every member $M=A(I_2\otimes|v\rangle)$ satisfies
$M^\dagger M=\|v\|^2I_2$, so every nonzero member has rank two.
The following lemma separates a normalized rank-one map from this subspace
with a norm bound independent of the auxiliary dimension.

\begin{lemma}[Bounded local annihilator]
\label{lower:annihilator}
Let $K=|k\rangle\langle0|$, where $|k\rangle\in H$ is a unit vector.
There is a matrix $L\in\operatorname{Hom}(\mathbb C^2,H)$ such that
the complex-linear functional $\ell(M)=\operatorname{tr}(L^\dagger M)$
satisfies
\begin{equation}
 \begin{gathered}
 \ell(K)=1,\qquad \ell(W_A)=\{0\},\\
 \|L\|_{\mathrm{HS}}\leq\sqrt2,\qquad \|L\|_*\leq2.
 \end{gathered}
 \label{lower:annihilator-bounds}
\end{equation}
The last norm is the sum of the singular values of $L$.
\end{lemma}

\begin{proof}
Set
\begin{equation}
 \begin{aligned}
 |a\rangle&=(\langle0|\otimes I_E)A^\dagger|k\rangle,
 \\[-2pt]
 L&=|k\rangle\langle0|
   -A(|1\rangle\otimes|a\rangle)\langle1|.
 \end{aligned}
\end{equation}
The first column of $L$ is $|k\rangle$, so $\ell(K)=1$. For every
$|v\rangle\in E$,
\begin{equation}
 \begin{aligned}
 \ell\bigl(A(I_2\otimes|v\rangle)\bigr)
 &=\langle k|A(|0\rangle\otimes|v\rangle)\\
 &\quad-\langle a|v\rangle=0.
 \end{aligned}
\end{equation}
The two columns give
$\|L\|_{\mathrm{HS}}^2=1+\|a\|^2\leq2$. Since $L$ has rank at
most two, $\|L\|_*\leq\sqrt2\|L\|_{\mathrm{HS}}\leq2$.
\end{proof}

The use of the entire subspace $W_A$ permits an arbitrary auxiliary
input, including entanglement with other blocks, with no projection on
the auxiliary outputs inside a block. Next, we combine these single-site
annihilators across all sites to obtain one linear functional that kills
every history in a coherent sum simultaneously.

\begin{lemma}[Common product witness]
\label{lower:product-witness}
Suppose a map from $N$ qubits to
$(\bigotimes_{i=1}^N H_i)\otimes H_R$ decomposes over a finite set
$\mathcal{H}$ of histories as
\begin{equation}
 T=\sum_{h\in\mathcal{H}} T_h,\qquad
 T_h\in\left(\bigotimes_{i=1}^N W_{A_i(h)}\right)\otimes H_R.
 \label{lower:history-subspaces}
\end{equation}
Let $r_i$ be the number of distinct unitaries $A_i(h)$ at position $i$
across $h\in\mathcal{H}$.
Fix unit vectors $|k_i\rangle\in H_i$ and $|\rho\rangle\in H_R$, and
write
\begin{equation}
 T_{\mathrm{ideal}}=\left(\bigotimes_{i=1}^N |k_i\rangle\langle0|\right)
       \otimes|\rho\rangle.
\end{equation}
If
\begin{equation}
 |\mathcal{H}|\prod_{i=1}^N(1-1/r_i)<1,
 \label{lower:witness-condition}
\end{equation}
there is a complex-linear functional $F$ with
\begin{equation}
 \begin{gathered}
 F(T)=0,\quad F(T_{\mathrm{ideal}})=1,\\
 |F(M)|\leq2^{N/2}\|M\|_{\mathrm{HS}},\\
 |F(M)|\leq2^N\|M\|_{\mathrm{op}}.
 \end{gathered}
 \label{lower:product-bounds}
\end{equation}
\end{lemma}

\begin{proof}
For each distinct unitary at site $i$, choose a functional from
Lemma~\ref{lower:annihilator} with target
$K_i=|k_i\rangle\langle0|$. Independently at each site, choose one of
these $r_i$ functionals uniformly. A particular history is annihilated
if at least one site chooses the functional assigned to $A_i(h)$.
Its probability of surviving is consequently at most
$\prod_i(1-1/r_i)$. Annihilating one local subspace annihilates every
element of its tensor product with the other spaces, so this statement
also applies to an entangled $T_h$.

By~\eqref{lower:witness-condition}, the expected number of surviving
histories is less than one. That number is a nonnegative integer, so
some choice annihilates all histories. Fix such a choice, and tensor
the local functionals with $\langle\rho|$ on $H_R$. This gives
$F(T)=0$ and $F(T_{\mathrm{ideal}})=1$.

Up to the canonical ordering of tensor factors, the matrix representing
$F$ is $(\bigotimes_i L_i)\otimes|\rho\rangle$. Multiplicativity of
the Hilbert--Schmidt and trace norms gives bounds $2^{N/2}$ and $2^N$
on these norms. Hilbert--Schmidt duality and trace/operator norm
duality prove~\eqref{lower:product-bounds}.
\end{proof}

\subsection{Light-cone factorization with an entangled background}
\label{lower:subsec-cut}

The next three subsections are devoted to satisfying the hypotheses of
Lemma~\ref{lower:product-witness} for a constant-depth, linear-size
fanout circuit: here we introduce a cut invariant that maintains the
local subspace structure~\eqref{lower:history-subspaces} despite
arbitrary prior entanglement and control projectors,
Section~\ref{lower:subsec-selection} bounds the history count and local
dependence to meet the counting condition~\eqref{lower:witness-condition},
and Section~\ref{lower:subsec-witness} invokes the resulting witness on
the zero-answer branch. A fanout with control $c$
and target set $J$ has the expansion
\begin{equation}
 F_{c,J}=\sum_{h\in\{0,1\}}
     |h\rangle\langle h|_c\otimes\bigotimes_{j\in J}X_j^h.
 \label{lower:fanout-expansion}
\end{equation}
Each expanded fanout contributes one binary label. Its target factors
are unitary, and its control factor is a projector.

We describe an invariant that does not impose any independence
condition on the auxiliary background. An \emph{admissible cut} consists
of a set $I$ of active original input qubits and pairwise disjoint
blocks $(S_i)_{i\in I}$, where $S_i$ contains input wire $i$. Applying
\eqref{lower:fanout-expansion} to $q_0$ fanouts of the prefix writes the
prefix unitary as a sum of operators $U_h$ over histories
$h\in\{0,1\}^{q_0}$. Every $U_h$ factors as
\begin{equation}
 U_h=\left(\bigotimes_{i\in I}A_i(h)\right)B_h.
 \label{lower:cut-factorization}
\end{equation}
Each $A_i(h)$ is unitary on $S_i$, and
$B_h=I_I\otimes\widetilde B_h$ is the identity on the tensor product
of the active original input wires. It may act on every other wire,
including auxiliary wires in the blocks. For each $i$, a fixed subset
$\Lambda_i$ of the $q_0$ label coordinates determines $A_i(h)$: histories
agreeing on $\Lambda_i$ give the same local unitary. The bounds at the cut
are
\begin{equation}
 |S_i|\leq B,\qquad |\Lambda_i|\leq t.
 \label{lower:cut-bounds}
\end{equation}
The active set, the blocks, and the sets $\Lambda_i$ are independent of the
values of the history labels. Throughout the construction, all choices
of blocks and gates depend only on circuit wiring, including fanout
control/target roles, and fixed orderings. Original input
qubits removed from the active set are subsequently fixed to zero.

The following observation explains how a block can acquire wires with
an arbitrary prior history.

\begin{lemma}[Discarding and enlarging blocks]
\label{lower:background}
Suppose~\eqref{lower:cut-factorization} holds. Choose a subset $J$ of
the active inputs and enlarged, pairwise disjoint blocks
$S_i'\supseteq S_i$ for $i\in J$. Suppose a subsequent history
operator factors as
\begin{equation}
 G_h=\left(\bigotimes_{i\in J}G_i(h)\right)G_b(h),
\end{equation}
where each $G_i(h)$ is unitary on $S_i'$ and $G_b(h)$ is disjoint from
all $S_i'$. Then the new prefix has an admissible factorization for
the active set $J$, with local unitaries
\begin{equation}
 A_i'(h)=G_i(h)\bigl(A_i(h)\otimes I_{S_i'\setminus S_i}\bigr).
 \label{lower:acquired-local}
\end{equation}
If $G_i(h)$ depends on a fixed set of at most $u_i$ additional labels,
then $A_i'(h)$ depends on at most $t+u_i$ labels.
\end{lemma}

\begin{proof}
Let $A_J$ denote the product of the old local unitaries indexed by
$J$, and let $A_D$ denote the product for the discarded inputs.
Disjoint old blocks give $U_h=A_JA_DB_h$. Since $G_b$ is disjoint
from the enlarged chosen blocks, it commutes with $A_J$. Therefore
\begin{equation}
 G_hU_h=(G_JA_J)(G_bA_DB_h),\qquad
 G_J=\bigotimes_{i\in J}G_i(h).
 \label{lower:background-algebra}
\end{equation}
The first factor is the tensor product of~\eqref{lower:acquired-local}.
Every factor in $G_bA_DB_h$ acts identically on each original input in
$J$, so the second factor is an allowed background. The dependence
of~\eqref{lower:acquired-local} is contained in the union of its two
fixed coordinate sets.

An old operation on a newly acquired wire stays in $A_DB_h$ or $B_h$.
It is not moved through the gate that acquires that wire. This applies
to an old projector as well as to an old unitary, and allows discarded
blocks to be entangled with the newly acquired wires.
\end{proof}

For later use, fix every nonactive original input to zero and initialize
the auxiliary qubits. Because $B_h$ is the identity on the active
inputs, it produces a vector $|\beta_h\rangle$ on their complement.
For a block $S_i$, order its factors with original input $i$ first and
write $H_{S_i}=\mathbb C^2\otimes E_i^{\mathrm{aux}}$. Expanding
$|\beta_h\rangle$ in product bases for the spaces
$E_i^{\mathrm{aux}}$ and the remaining wires proves that the resulting
history map lies in
\begin{equation}
 \left(\bigotimes_i W_{A_i(h)}\right)\otimes H_R.
 \label{lower:background-subspace}
\end{equation}
This conclusion does not require $|\beta_h\rangle$ to be a product
vector.

\subsection{Selecting disjoint light cones with few expanded fanouts}
\label{lower:subsec-selection}

The main structural step is a depth induction that propagates the
admissible-cut invariant through all $d$ layers. At each layer, an
arity gap separates small gates (which can be absorbed into disjoint
light-cone blocks) from large fanouts (which are few enough to expand
into histories), ensuring that the total number of expanded fanouts
stays small enough to satisfy~\eqref{lower:witness-condition}.

\begin{lemma}[Disjoint light-cone selection]
\label{lower:selection}
Fix an integer $d\geq0$, a real $C>0$, and integers $B\geq1$ and
$t\geq0$. Write $\gamma_d=1-2^{-d}$. There are constants
$\beta>0$, $\tau_{\max}\geq0$, and an integer $N_0$ with the following
property.

Consider an admissible cut with $N\geq N_0$ active inputs satisfying
\eqref{lower:cut-bounds}. Suppose its unexpanded suffix has at most
$d$ disjoint-gate layers and total arity at most $CN$. Fix a
distinguished output wire. There is a choice, determined by the circuit
wiring (including fanout control/target roles) and fixed orderings, of a final
active set of size $N_f\geq\beta N$ and of $q_{\mathrm{new}}$ fanouts
in the suffix to expand such that the final cut has the
factorization~\eqref{lower:cut-factorization} with pairwise disjoint
blocks of size bounded in terms of $d,C,B,t$, its blocks avoid the
distinguished output, and each local unitary depends
on a fixed set of at most $s$ label coordinates for a nonnegative
integer $s$ satisfying
\begin{equation}
 s\leq\tau_{\max},\qquad
 q_{\mathrm{new}}\leq\gamma_d N_f2^{-s}.
 \label{lower:selection-charge}
\end{equation}
The label count $s$ includes old and new labels and is the actual
branch-dependent bound used in~\eqref{lower:selection-charge} (whereas
$\tau_{\max}$ is a uniform upper bound used when setting cutoffs one
level earlier), while $q_{\mathrm{new}}$ counts only newly expanded
fanouts. The proof only charges gates of arity at least $3$ (or at least
$k+1$ when arbitrary $k$-qubit gates are allowed for free), and all
constants are independent of the old history family, the auxiliary
dimension, and $N$.
\end{lemma}

\begin{proof}
We induct on $d$. At each positive-depth step, the layer construction
bounds block size and local label dependence. The arity cutoff limits the current
layer to $2^{-d}N_f2^{-s}$ new expansions, leaving
$\gamma_{d-1}N_f2^{-s}$ for the remaining layers.

For $d=0$, discard the at-most-one block containing
the distinguished output. Lemma~\ref{lower:background}, with no new
gates, preserves admissibility. For $N\geq2$ the final active set has
size at least $N/2$. We may take
\begin{equation}
 \beta=\frac12,\quad \tau_{\max}=s=t,\quad
 N_0=2,\quad q_{\mathrm{new}}=0.
 \label{lower:selection-base}
\end{equation}

Suppose now that $d\geq1$ and the lemma holds at depth $d-1$.
Empty initial layers may be inserted if the suffix has fewer than
$d$ layers. Choose an integer $J>4C$ and construct disjoint integer
arity intervals $[T_j,U_j)$, starting with $T_1=3$. Once $T_j$ is
known, invoke the induction hypothesis with parameters
\begin{equation}
 \begin{gathered}
 d-1,\qquad C_j=2CBT_j,\qquad B_j=BT_j,\\
 t_j=t+B.
 \end{gathered}
 \label{lower:recursive-parameters}
\end{equation}
Denote its constants by $\beta_j$, $\tau_j$, and $N_{0,j}$.
Choose an integer $U_j$ such that
\begin{equation}
 U_j\geq\max\left\{T_j+1,\ 8C,
             \frac{2^{d+1}CBT_j}{\beta_j}2^{\tau_j}\right\},
 \qquad T_{j+1}=U_j
 \label{lower:cutoff-choice}
\end{equation}
when a next interval is needed. These choices are well-founded:
the recursive constants depend on $T_j$, which is already fixed,
and not on $U_j$. Every recursive invocation decreases the depth,
and only finitely many intervals are constructed.

The total arity of gates in the current layer is at most $CN$.
The intervals are disjoint, so some interval has gate-arity mass at
most $CN/J<N/4$. Choose one by a fixed tie-breaking rule and denote
its endpoints by $T,U$.

First discard every block meeting a gate of arity in $[T,U)$.
There are fewer than $N/4$ such blocks: choose one incident wire for
each discarded block, and use the disjointness of blocks to charge
these choices to distinct wires in these gates. These middle-arity
gates will be background operations.

Every gate of arity at least $U\geq3$ is a fanout. There are at most
$CN/U\leq N/8$ such gates. Discard each remaining block containing
one of their control wires, and expand all these fanouts using
\eqref{lower:fanout-expansion}. At least $5N/8$ blocks remain, and
none of their wires carries one of the new control projectors.

On these blocks, form a graph by joining two blocks when a gate of
arity less than $T$ meets both. Each block has at most $B$ wires,
and each wire meets at most one gate in the layer. Thus the degree
is at most $B(T-1)$. A greedy independent set, using a fixed ordering
of the input labels, has size $N_1$ satisfying
\begin{equation}
 N_1\geq\frac{5N/8}{B(T-1)+1}\geq\frac{N}{2BT}.
 \label{lower:first-population}
\end{equation}
Discard all other active inputs. No small gate meets two chosen
blocks. Assign every small gate meeting a chosen block to that
block and add its support to the block. The resulting blocks are
pairwise disjoint and have size at most $BT$.

Assign the target factors of expanded fanouts on old chosen block
wires to their respective blocks. At most $B$ distinct new labels
are introduced in any one local factor. Indeed, each such label
has a target on an old block wire, and each old wire belongs to at
most one gate in this layer. A wire newly acquired from a small
gate cannot also be in a large fanout in the same layer. Hence
every new local factor depends on a fixed set of at most $t+B$
labels.

All other factors in the layer are disjoint from the enlarged
chosen blocks. For middle gates and background parts of large
fanouts, this follows from disjoint gate supports and the preceding
discard steps. A small gate meeting no old chosen block cannot
meet a newly acquired wire, since that wire already belongs to
the small gate that acquired it. Lemma~\ref{lower:background}
therefore gives an admissible cut with the parameters
$B_j=BT$ and $t_j=t+B$. In particular, earlier history dependence
on an acquired wire is part of the background and does not enlarge
the local coordinate set.

The remaining $d-1$ layers have total arity at most $CN$, and
\eqref{lower:first-population} gives
$CN\leq(2CBT)N_1$. We may apply the induction hypothesis with the
parameters in~\eqref{lower:recursive-parameters}. For the selected
interval $j$, it yields
\begin{equation}
 \begin{gathered}
 N_f\geq\beta_jN_1\geq\frac{\beta_j N}{2BT},\qquad
 s\leq\tau_j,\\
 q_{\mathrm{future}}\leq\gamma_{d-1}N_f2^{-s}.
 \end{gathered}
 \label{lower:future-charge}
\end{equation}
The fanouts expanded in the current layer number at most $CN/U$.
By~\eqref{lower:cutoff-choice} and~\eqref{lower:future-charge},
\begin{equation}
 q_{\mathrm{current}}
 \leq\frac{CN}{U}
 \leq\frac{\beta_jN}{2^{d+1}BT}2^{-\tau_j}
 \leq2^{-d}N_f2^{-s}.
 \label{lower:current-charge}
\end{equation}
Since $\gamma_{d-1}+2^{-d}=\gamma_d$, adding the current and future
contributions proves~\eqref{lower:selection-charge}.

Uniform constants for all possible selected intervals are
\begin{equation}
 \begin{gathered}
 \beta=\min_j\frac{\beta_j}{2BT_j},\qquad
 \tau_{\max}=\max_j\tau_j,\\
 N_0=\max\left\{2,\ \max_j
          \left\lceil2BT_jN_{0,j}\right\rceil\right\}.
 \end{gathered}
 \label{lower:uniform-constants}
\end{equation}
The threshold ensures that the population $N_1$ reaches the
recursive threshold for every interval. The final blocks obey the
size bound of the recursive call with block parameter $BT_j$, and the
maximum of these bounds over $j$ depends only on $d,C,B,t$; in
the base case the bound is $B$. Note that only gates of arity at least
$T_1=3$ enter the interval masses, the large-fanout bound $CN/U$, and
the recursive arity budget (setting $T_1=k+1$ allows unlimited free
$k$-qubit gates). All choices were made from
circuit wiring, including fanout control/target roles, and fixed orderings,
so they apply simultaneously
to every history. This completes the induction.
\end{proof}

\subsection{Separating the zero-answer branch from ideal OR}
\label{lower:subsec-witness}

Consider a circuit with $m$ active data inputs and all other wires
initially zero. Fix its designated answer wire. Start at the empty
prefix with one input per block, so $B=1$ and $t=0$. For fixed depth
and a fixed bound on size divided by $m$, apply
Lemma~\ref{lower:selection}. For sufficiently large $m$, it gives
$N\geq\beta m$ chosen inputs and $q$ expanded fanouts, with a label-dependence
bound $s$, such that
\begin{equation}
 q\leq N2^{-s}.
 \label{lower:application-charge}
\end{equation}
The final blocks avoid the answer wire. Fix the discarded data
inputs to zero and apply the projector $|0\rangle\langle0|$ to the
final answer wire, which remains in the codomain as part of $H_R$.
The resulting map $T$ has the form
\eqref{lower:history-subspaces} by
\eqref{lower:background-subspace}. The projection acts on the
remaining system and preserves that membership. The history set $\mathcal{H}=\{0,1\}^q$ has size $|\mathcal{H}|=2^q$,
and each chosen input sees at most $2^s$ distinct local unitaries.
Consequently
\begin{equation}
 \begin{aligned}
 |\mathcal{H}|\prod_i(1-1/r_i)
 &\leq\exp\bigl(q\ln2-N2^{-s}\bigr)\\
 &\leq\exp\bigl((\ln2-1)N2^{-s}\bigr)<1.
 \end{aligned}
 \label{lower:application-witness}
\end{equation}
If any $r_i=1$, the product on the left is zero and the same
conclusion holds.

For the ideal clean OR computation, the corresponding branch is
\begin{equation}
 T_{\mathrm{ideal}}=|0_{\mathrm{all}}\rangle\langle0^N|
   =\left(\bigotimes_i|0_{S_i}\rangle\langle0|\right)
      \otimes|0_R\rangle.
 \label{lower:ideal-branch}
\end{equation}
Indeed, every nonzero chosen input gives answer one, and the zero
input gives the all-zero output. Lemma~\ref{lower:product-witness}
therefore gives a functional with $F(T)=0$ and $F(T_{\mathrm{ideal}})=1$,
with the norm bounds in~\eqref{lower:product-bounds}. The
construction of $F$ did not assume that the actual circuit was
exact or clean.

\subsection{Coherent and Boolean lower bounds via input restriction}
\label{lower:subsec-bounds}

This subsection completes the proof of Theorem~\ref{thm:lower}, using the
coherent error~\eqref{eq:coherent-error} and Boolean
error~\eqref{eq:boolean-error}: Theorem~\ref{lower:coherent} establishes
Eq.~\eqref{eq:headline-lower}, Theorem~\ref{lower:boolean} establishes
Eq.~\eqref{eq:headline-boolean}, and Corollary~\ref{lower:exact}
(together with Eq.~\eqref{eq:size-width} at fixed depth) yields the exact
size, workspace, and exponential-accuracy consequences.

\begin{theorem}[Coherent OR lower bound]
\label{lower:coherent}
For every fixed depth $D\geq0$, size coefficient $C>0$, and
$\alpha\in(0,1]$, there is $n_0(D,C,\alpha)$ such that every
$n$-input circuit $V$ of depth at most $D$ and size at most $Cn$ obeys
\begin{equation}
 \epsilon(V)\geq2^{-\alpha n}\qquad(n\geq n_0).
 \label{lower:coherent-lower}
\end{equation}
\end{theorem}

\begin{proof}
Put $m=\lfloor\alpha n\rfloor$, fix all but $m$ data inputs to
zero, and initialize the answer to zero. For sufficiently large
$n$, we have $m\geq\alpha n/2$, so the same physical circuit has
size at most $(2C/\alpha)m$. The discarded data wires are now
additional zero-initialized auxiliary wires. Restriction is an
isometric embedding of the input space, and hence does not
increase the error in~\eqref{eq:coherent-error}.

The size coefficient $2C/\alpha$ is fixed. Once $m$ exceeds the
selection threshold, the preceding construction gives $N\leq m$
chosen inputs and a witness $F$. Further input restriction is
isometric and the answer projection is a contraction, so
$\|T-T_{\mathrm{ideal}}\|_{\mathrm{op}}\leq\epsilon(V)$. Thus
\begin{equation}
 \begin{gathered}
 1=|F(T_{\mathrm{ideal}}-T)|\leq2^N\epsilon(V),\\
 \epsilon(V)\geq2^{-N}\geq2^{-m}\geq2^{-\alpha n}.
 \end{gathered}
\end{equation}
The threshold can depend on $\alpha$ through the selection
constants. No uniform control as $\alpha\to0$ is required.
\end{proof}

For a unitary Boolean evaluator $E$, define $p(E)$ as the largest
probability, over computational-basis inputs, of measuring an
incorrect designated answer. All auxiliary inputs are zero, but
the evaluator may disturb the data and leave arbitrary garbage.

\begin{theorem}[Boolean OR lower bound]
\label{lower:boolean}
For every fixed $D\geq0$, $C>0$, and $\alpha\in(0,1]$, there is
$n_0'(D,C,\alpha)$ such that every unitary Boolean evaluator $E$ for
$n$-input OR of depth at most $D$ and size at most $Cn$ obeys
\begin{equation}
 p(E)\geq2^{-2\alpha n-1}\qquad(n\geq n_0').
 \label{lower:boolean-lower}
\end{equation}
\end{theorem}

\begin{proof}
Add a fresh answer qubit $c$ in state $|0\rangle$. Apply $E$, copy
its designated answer $b$ to $c$ with a CNOT, and apply $E^\dagger$
to the original system. The resulting unitary $V$ has depth at
most $2D+1$ and size at most $2Cn+2\leq(2C+2)n$ (and wide-fanout arity
at most $2Cn$, since the copy CNOT has arity $2$). Inverses of all
permitted gates remain in the model.

Fix a basis input $x$, write $f(x)=\operatorname{OR}_n(x)$, and
decompose
\begin{equation}
 E|x,0\rangle=|\psi_{\mathrm{good}}\rangle
                         +|\psi_{\mathrm{bad}}\rangle
\end{equation}
according to whether answer $b$ is $f(x)$ or $1-f(x)$. The bad
component has squared norm $p_x\leq p(E)$. After copying, the
difference from $E|x,0\rangle\otimes|f(x)\rangle_c$ is
\begin{equation}
 |\psi_{\mathrm{bad}}\rangle\otimes
       (|1-f(x)\rangle-|f(x)\rangle)_c,
\end{equation}
whose norm is $\sqrt{2p_x}$. Applying $E^\dagger$ preserves that
norm. Hence $V$ differs from the ideal clean basis-state map
$|x,0\rangle|0\rangle_c\mapsto|x,0\rangle|f(x)\rangle_c$
by a vector of norm at most $\sqrt{2p(E)}$ on every basis input.

As in the previous theorem, first restrict to
$m=\lfloor\alpha n\rfloor$ data inputs. Apply the selection
construction to $V$, using $c$ as the distinguished answer. Its
depth and size coefficient remain fixed, so this is possible
for all sufficiently large $n$. On the resulting $N\leq m$
chosen inputs, project answer $c$ onto zero and let $T,T_{\mathrm{ideal}}$ be
the actual and ideal branch maps. The error matrix $T-T_{\mathrm{ideal}}$ has
$2^N$ columns, each of norm at most $\sqrt{2p(E)}$. Therefore
\begin{equation}
 \|T-T_{\mathrm{ideal}}\|_{\mathrm{HS}}\leq2^{N/2}\sqrt{2p(E)}.
\end{equation}
The Hilbert--Schmidt bound on the witness gives
\begin{equation}
 \begin{gathered}
 1=|F(T_{\mathrm{ideal}}-T)|\leq2^N\sqrt{2p(E)},\\
 p(E)\geq2^{-2N-1}\geq2^{-2\alpha n-1}.
 \end{gathered}
\end{equation}
This argument uses the basis-state guarantee through the column
bound; it does not infer a dimension-independent coherent error
bound from Boolean success probabilities.
\end{proof}

\begin{corollary}[Exact computation and exponential accuracy]
\label{lower:exact}
Every family of fixed-depth circuits computing exact clean OR has
arity-counted size $\omega(n)$. The same conclusion holds for exact
unitary Boolean evaluation with arbitrary garbage. Moreover, no
fixed-depth, linear-size family can have coherent error or worst-case
Boolean error at most $2^{-cn}$ for any fixed $c>0$ and all
sufficiently large $n$.
\end{corollary}

\begin{proof}
Zero error contradicts either error bound for every fixed linear
size coefficient once $n$ exceeds its threshold. Thus, for each
$C>0$, the size of an exact fixed-depth family is eventually greater
than $Cn$, which is precisely the stated $\omega(n)$ conclusion.
For coherent error at most $2^{-cn}$, choose
$0<\alpha<\min\{c,1\}$. Then
Theorem~\ref{lower:coherent} contradicts that bound for all
sufficiently large $n$. For Boolean error, choose
$0<\alpha<\min\{c/2,1\}$ and use
Theorem~\ref{lower:boolean}; the additive constant in the exponent
is dominated once $(c-2\alpha)n>1$.
\end{proof}

\begin{remark}[Explicit inverse-Ackermann size rates]
\label{lower:ackermann}
Fixing concrete choices $J=\lfloor 4C\rfloor+1$ and
$U_j=\lceil\max\{T_j+1,8C,2^{d+1}CBT_j 2^{\tau_j}/\beta_j\}\rceil$ in
Lemma~\ref{lower:selection} yields an explicit Ackermann-hierarchy bound
on $N_0(D,C,1,0)$ and hence explicit superlinear lower bounds for exact
$\OR_n$ at every fixed depth $D$ (including $S(n)=\Omega(n\log^* n)$ at
depth $2$); see Appendix~\ref{app:ackermann} (Lemma~\ref{ack:bound} and
Corollary~\ref{ack:rate}).
\end{remark}

\begin{corollary}[Mixed-unitary evaluators]
\label{lower:mixed}
Fix $D\ge 0$, $C>0$, and $\delta\in(0,1)$. Let a classical random
variable $R$, independent of the input, select a unitary Boolean
evaluator $E_R$ for $\OR_n$ of depth at most $D$ with clean workspace
and arbitrary garbage, and let
$p_{\mathrm{mix}}=\max_{x\in\{0,1\}^n}\mathbb E_R[\Pr[b_{\mathrm{out}}\ne\OR_n(x)\mid x,R]]$.
\begin{enumerate}[leftmargin=1.5em,itemsep=0.2em]
\item If $S(E_R)\le Cn$ almost surely, then $p_{\mathrm{mix}}\ge 2^{-3\delta n-1}$
for all sufficiently large $n$.
\item If $\mathbb E_R[S(E_R)]\le Cn$, then $p_{\mathrm{mix}}\ge 2^{-3\delta n-2}$
for all sufficiently large $n$.
\end{enumerate}
In both settings, no fixed-depth mixed-unitary family with linear (or
expected linear) arity can achieve worst-case Boolean error or
diamond-norm oracle error $2^{-cn}$ for any fixed $c>0$ and all
sufficiently large $n$.
\end{corollary}

\begin{proof}
Restrict every component $E_r$ to the same $m=\lfloor\delta n\rfloor$
inputs by setting the remaining $n-m$ inputs to zero, and write
$p_r(x)$ for the conditional error probability of $E_r$ on
$x\in\{0,1\}^m$. When $S(E_R)\le Cn$ almost surely, every component has
size at most $(2C/\delta)m$ for large $n$. By Theorem~\ref{lower:boolean}
applied with $\alpha=1$ at fixed depth $D$ and size coefficient
$2C/\delta$, once $m$ exceeds a common threshold independent of $r$,
every component satisfies $\max_{x\in\{0,1\}^m}p_r(x)\ge 2^{-2m-1}$.
Averaging over the restricted cube yields
\begin{equation}
 p_{\mathrm{mix}}
 \ge 2^{-m}\sum_{x\in\{0,1\}^m}\mathbb E_R[p_R(x)]
 \ge 2^{-m}\mathbb E_R\Bigl[\max_{x\in\{0,1\}^m}p_R(x)\Bigr]
 \ge 2^{-3m-1}
 \ge 2^{-3\delta n-1}.
\end{equation}
When only $\mathbb E_R[S(E_R)]\le Cn$ holds, Markov's inequality gives
$\Pr[S(E_R)\le 2Cn]\ge 1/2$; applying the same cube average on the
event $\{S(E_R)\le 2Cn\}$ (at size coefficient $4C/\delta$) gives
$p_{\mathrm{mix}}\ge \tfrac12\cdot 2^{-3m-1}\ge 2^{-3\delta n-2}$.
For any fixed $c>0$, choosing $0<\delta<\min\{1,c/3\}$ rules out
$p_{\mathrm{mix}}\le 2^{-cn}$ for all sufficiently large $n$. Since
half the diamond-norm distance between the mixed-unitary channel and
the ideal $\OR_n$ oracle upper-bounds the error probability on any
computational-basis input with answer initialized to $\ket{0}$, the same
obstruction holds in diamond norm.
\end{proof}

\section{Approximate OR from parities and block weights}
\label{upper:section}

To achieve constant depth and linear total gate arity simultaneously,
we compress an $n$-bit input onto a sublinear seed register of length
$k = \Theta(n/(\log^{(s)} n\,\log^{(s+1)} n))$ so that an existing superlinear exact OR~\cite{hoyer2005quantum,takahashi2016collapse}
on the compressed seed contributes only $o(n)$ total arity. Keeping the
compression cost linear requires each input bit to interact with only
constantly many seed qubits. A sparse linear parity test alone achieves
constant interaction degree and detects all low-weight nonzero inputs
exactly, acting like a classical LDPC code~\cite{gallager1962low}, yet every sparse linear map
leaves high-weight codewords undetected. We therefore pair the parity
test on a first seed register with independent block-weight phase tests
on a second seed register, which exponentially suppress all remaining
high-weight codewords while preserving linear total arity.

The section proceeds as follows. Section~\ref{upper:quantum} shows how
any diagonal phase test converts via an exact seed $\OR_k$ into a clean
coherent $\OR_n$ oracle.
Section~\ref{upper:graph} constructs sparse
three-bit parity checks to rule out low weight contributions, while Section~\ref{upper:generator} adds the independent block-weight phases
to bound the return amplitude on all nonzero inputs.
Section~\ref{upper:constants} counts the total gate arity and depth, and
Section~\ref{upper:uniformity} proves Theorem~\ref{thm:upper} and
Corollary~\ref{thm:nonuniform}.

\subsection{From diagonal phase tests to a clean OR oracle}
\label{upper:quantum}

We first reduce constructing an approximate clean $\OR_n$ oracle to
designing a diagonal phase function $p(x,u)$ on a small seed register
whose average over $u$ is small for every $x\ne0$. Let $p(x,u)$ have modulus one, where $x$ is the input and $u$ is a
$k$-bit seed. Assume $p(0,u)=1$ for every $u$. Write $P$ for the
diagonal unitary with these entries and $H_K$ for Hadamards on the seed.
The operation $A=H_KPH_K$ preserves $x$. On its $x$ sector the
amplitude of returning the seed to zero is
\begin{equation}
 a_x=\langle0^k|A_x|0^k\rangle
     =2^{-k}\sum_u p(x,u).
 \label{upper:zero-amplitude}
\end{equation}

\begin{lemma}[Phase-to-OR conversion]
\label{upper:bias-to-or}
Let $R$ be an exact clean OR on the seed, acting on an arbitrary answer
qubit. The coherent error of $A^\dagger R A$ on zero-initialized
workspace is $2\max_{x\ne0}|a_x|$. The Boolean error at a nonzero
basis input $x$ is $|a_x|^2$. The zero input is exact.
\end{lemma}

\begin{proof}
Because $A=H_KPH_K$ is block-diagonal in the computational basis of the
input $x$, the circuit $A^\dagger RA$ acts independently on each input
sector $x$ as $A_x^\dagger RA_x$ on the seed and answer registers (with
the clean internal workspace of $R$ restored to zero). For $x=0$,
$p(0,u)=1$ gives $P_0=I$ and hence $A_0=H_K^2=I$, so
$A_0^\dagger RA_0(|0^k\rangle\otimes|\phi\rangle)=|0^k\rangle\otimes|\phi\rangle$,
matching ideal $\OR_n$ with zero error.

For any nonzero input $x\ne0$, let $\Pi_0=|0^k\rangle\langle0^k|$. On the
initialized workspace of the exact seed OR,
$R=\Pi_0\otimes I+(I-\Pi_0)\otimes X=I\otimes X+\Pi_0\otimes(I-X)$.
Using unitarity $A_x^\dagger A_x=I$ to factor out $I\otimes X$, we obtain
\begin{equation*}
 A_x^\dagger R A_x - I\otimes X
 = A_x^\dagger (R - I\otimes X) A_x
 = (A_x^\dagger \Pi_0 A_x)\otimes (I - X).
\end{equation*}
Applying this operator to $|0^k\rangle\otimes|\phi\rangle$ and using
$\Pi_0 A_x|0^k\rangle = |0^k\rangle\langle 0^k|A_x|0^k\rangle = a_x|0^k\rangle$
gives, for every unit answer state $|\phi\rangle$,
\begin{align}
 &(A_x^\dagger R A_x-I\otimes X)(|0^k\rangle\otimes|\phi\rangle)
 \nonumber\\
 &\qquad=a_x A_x^\dagger |0^k\rangle\otimes(I-X)|\phi\rangle .
 \label{upper:error-vector}
\end{align}
Because $A_x^\dagger|0^k\rangle$ has unit norm, the error vector in
sector $x$ has norm $|a_x|\,\|(I-X)|\phi\rangle\|$, whose maximum over
unit states $|\phi\rangle$ is $2|a_x|$ (attained at
$|\phi\rangle=|{-}\rangle$, where $(I-X)|{-}\rangle=2|{-}\rangle$). By
orthogonality of the input sectors, the operator-norm coherent error is
$2\max_{x\ne0}|a_x|$. For Boolean evaluation with target initialized to
$|0\rangle$, applying $R$ to $A_x|0^k\rangle\otimes|0\rangle$ leaves the
answer in $|0\rangle$ with probability $\|\Pi_0 A_x|0^k\rangle\|^2=|a_x|^2$,
and reversing $A_x$ acts only on the seed without changing this
probability.
\end{proof}

Fix an integer $s\ge1$. For the uniform compiler define
$\lambda_0(n)=n$ and
\begin{equation}
 \lambda_{j+1}(n)=\max\{2,\lceil\log_2(\lambda_j(n)+1)\rceil\}.
 \label{upper:rounded-log}
\end{equation}
For fixed $j\ge1$, $\lambda_j(n)=\Theta(L_j(n))$, where
$L_j(n)=\log^{(j)}n$ denotes the $j$-fold iterated natural logarithm.

\subsection{Sparse parity checks from a large-girth bipartite graph}
\label{upper:graph}

Our compression of the OR function consists of two steps. In this section, we assign each data bit to three parity checks via a large-girth bipartite graph to rule out low-weight inputs below a guaranteed code distance $t$, while the next section further suppresses higher-weight codewords, assembling an approximately clean $\OR_n$.

\begin{lemma}[Large-girth bipartite graph]
\label{upper:greedy-graph}
Let $n,m,D$ be positive integers with $D\ge2$ and
$U=m-\lfloor(3n-1)/D\rfloor\ge3$.  Define
\begin{equation}
 \begin{aligned}
 \rho&=2(D-1),\\
 r&=\max\left\{j\ge0:2\sum_{i=0}^{j}\rho^i<U\right\},
 \qquad g=2r+4.
 \end{aligned}
 \label{upper:girth-bound}
\end{equation}
There is a deterministic polynomial-time construction of a simple
bipartite graph with $n$ left vertices of degree three, $m$ right
vertices of degree at most $D$, and girth at least $g$.
\end{lemma}

\begin{proof}
Start with no edges and process the left vertices in order, adding three
edges at each vertex before proceeding to the next.  Before an insertion,
there are at most $3n-1$ edges.  At most $\lfloor(3n-1)/D\rfloor$
right vertices have degree $D$, so at least $U$ are unsaturated.

The current left vertex $u$ has degree at most two.  Breadth-first
exploration from $u$ reaches at most
\begin{equation}
 2\sum_{i=0}^{r}[2(D-1)]^i<U
 \label{upper:ball-bound}
\end{equation}
right vertices within distance $2r+1$.  Each right vertex has at most
$D-1$ further left neighbors, and each reached left vertex has at most
two further right neighbors.  Choose the least unsaturated right vertex
outside this ball and join it to $u$.  It is not already adjacent to $u$.
Every old path to it has odd length at least $2r+3$, so the new edge
creates no cycle shorter than $g=2r+4$.

The strict inequality guarantees an available endpoint at every step.
After $3n$ insertions every left degree is three.  A breadth-first search
and a scan of right vertices implement each step in polynomial time.
\end{proof}

Because the geometric sum in~\eqref{upper:girth-bound} grows as
$\Theta(\rho^r)$ for every $\rho\ge2$, the resulting girth satisfies
$g=2\log_\rho U+O(1)$, which is logarithmic in the graph size up to the
logarithm base $\rho=2(D-1)$ whenever $U=\Theta(m)$. We now turn the
large-girth graph of Lemma~\ref{upper:greedy-graph}
into $n$ three-bit parity forms $L_i(y)$ on $m=\Theta(n/(L_s(n)L_{s+1}(n)))$ check
qubits and show that this girth (with $g=\Theta(\log n/L_{s+1}(n))$)
forces a guaranteed minimum dependency weight of at least $t$ (a lower bound on the minimum distance of the corresponding linear code). For $n\ge2$, choose
\begin{equation}
 c=\lambda_s(n)\lambda_{s+1}(n),\qquad m=\left\lceil\frac nc\right\rceil,
 \qquad D=\left\lceil\frac{6n}{m}\right\rceil.
 \label{upper:parameters}
\end{equation}
Use the graph construction when
\begin{equation}
 m\ge5.
 \label{upper:graph-guard}
\end{equation}
Then $D\ge2$ and $U>m/2\ge5/2$, so the hypotheses of
Lemma~\ref{upper:greedy-graph} hold.  For fixed $s$, the condition $m\ge5$ fails
at only finitely many input lengths; those lengths will use exact OR.
For the constructed graph, write the three ordered neighbors of left
vertex $i$ as $a_i,b_i,c_i$ and set
\begin{equation}
 L_i(y)=y_{a_i}+y_{b_i}+y_{c_i}\pmod2,
 \qquad y\in\{0,1\}^m.
 \label{upper:linear-map}
\end{equation}
Interpreting the bipartite graph as the parity-check graph of a sparse
linear code, a dependency $\sum_{i\in S}L_i=0$ means that the indicator
vector of $S$ satisfies every parity check, so the following lower bound
on $|S|$ corresponds to Tanner's classical girth-based minimum-distance
argument~\cite{tanner1981recursive}.

\begin{lemma}[Minimum dependency weight]
\label{upper:dependency}
Every nonempty set $S\subseteq\{1,\ldots,n\}$ satisfying
$\sum_{i\in S}L_i=0$ has $|S|\ge t$, where
\begin{equation}
 t=\begin{cases}
 2^{h+1}-2,&g=4h,\\
 3\cdot2^h-2,&g=4h+2.
 \end{cases}
 \label{upper:dependency-parameters}
\end{equation}
\end{lemma}

\begin{proof}
Because $\sum_{i\in S}L_i(y)=0\pmod2$ for all $y\in\{0,1\}^m$, every
right vertex of the bipartite graph is adjacent to an even number of
left vertices in $S$. Consider the subgraph induced by $S$ and its
active right neighbors, in which every vertex in $S$ has degree three
and every active right vertex has positive even degree. Pair the
incident edges at each active right vertex arbitrarily and replace each
pair by an edge joining its two left endpoints in $S$. Because the
bipartite graph is simple, the two endpoints of each pair are distinct,
yielding a loopless $3$-regular (cubic) multigraph on the vertex set
$S$. Any cycle of length $\ell$ in this cubic multigraph lifts to a
closed trail of length $2\ell$ with no repeated edges in the bipartite
graph, which contains a simple cycle of length at most $2\ell$; hence
the cubic multigraph has girth at least $g/2$.

Because this cubic multigraph has vertex set $S$ and girth at least
$g/2$, breadth-first exploration up to half the girth is collision-free
and hence tree-like (any collision would create a cycle shorter than
$g/2$), so counting the nodes in the resulting $3$-regular tree lower
bounds $|S|$. Specifically, for $g=4h+2$, a breadth-first tree of depth
$h$ rooted at any vertex in $S$ gives
$|S|\ge 1+3\sum_{j=0}^{h-1}2^j=3\cdot2^h-2=t$; for $g=4h$, two disjoint
depth-$(h-1)$ trees grown from the two distinct endpoints of an edge
(without reusing that edge) give
$|S|\ge 2\sum_{j=0}^{h-1}2^j=2^{h+1}-2=t$, including $g=4$ ($h=1$) from
the two endpoints alone.
\end{proof}

For sufficiently large $n$,
\begin{equation}
 \begin{aligned}
 m&=\Theta\!\left(\frac{n}{L_s(n)L_{s+1}(n)}\right),& D&=\Theta(L_s(n)L_{s+1}(n)),\\
 \log m&=\log n-O(L_{s+1}(n)),&
 \log D&=(1+o(1))L_{s+1}(n).
 \end{aligned}
 \label{upper:parameter-growth}
\end{equation}
Here $U=\Theta(m)$ and $\log\rho=(1+o(1))L_{s+1}(n)$.
The geometric sum in \eqref{upper:girth-bound} gives
$r=\log m/\log\rho+O(1)$.  Consequently,
\begin{equation}
 \begin{aligned}
 g&=(2+o(1))\frac{\log n}{L_{s+1}(n)},\\
 \log t&=\left(\frac{\log2}{2}+o(1)\right)
            \frac{\log n}{L_{s+1}(n)}.
 \end{aligned}
 \label{upper:t-growth}
\end{equation}
Equivalently, because the guaranteed distance bound $t=2^{\Omega(g)}$ is
exponential in the girth while the growing right degree
$D=\Theta(L_s(n)L_{s+1}(n))$ divides the girth by $\log D=(1+o(1))L_{s+1}(n)$, the
resulting guaranteed minimum dependency weight scales as
$t=n^{(\frac12\log2+o(1))/L_{s+1}(n)}$, sitting just below any fixed
power of $n$ while far exceeding every polylogarithmic threshold.

\subsection{Suppressing high-weight codewords with block-weight phases}
\label{upper:generator}

The sparse parity test annihilates every nonzero input of weight below
$t$, leaving only high-weight codewords. To suppress those remaining
inputs while maintaining linear total arity, we partition the $n$ input
bits into blocks of size at most $b$ and attach one independent phase
probe to each block (Hamming-weight phases also appear in the exact OR
reduction of H\o yer and \v Spalek~\cite{hoyer2005quantum}, whereas here
each block uses a single probe). Specifically, set
$b=2^{\lceil\log_2 c\rceil}$ and $\theta=\pi/b$. Partition the $n$ data
positions into $\lfloor n/b\rfloor$ blocks of size $b$, and split the
remainder into blocks whose sizes are the distinct powers of two in its
binary expansion. Every block size $d_j$ is then a power of two at most
$b$ (which ensures that the control rotation in Section~\ref{upper:constants}
is a single dyadic phase gate), and the total number of blocks $v$
satisfies
\begin{equation}
 v\le n/b+\log_2 b.
 \label{upper:block-count}
\end{equation}

We combine the parity register $y\in\{0,1\}^m$ and the block-probe
register $z\in\{0,1\}^v$ into one seed register of length $k=m+v$.
Letting $w_j(x)\in\{0,\dots,d_j\}$ denote the Hamming weight of $x$ in
block $j$, we define the diagonal phase function in
Eq.~\eqref{upper:zero-amplitude} by
\begin{equation}
 p(x,y,z)=(-1)^{\sum_i x_i L_i(y)}
          \exp\!\left(i\theta\sum_j z_j w_j(x)\right).
 \label{upper:block-phase}
\end{equation}
Because $\theta=\pi/b$ and $w_j(x)\le d_j\le b$, the phase angle
$\theta w_j(x)$ lies in $[0,\pi]$ and can never wrap back to $2\pi$ on a
nonzero block.

\begin{proposition}[Block-weight phase bound]
\label{upper:explicit-bias}
Suppose every nonempty linear dependency among the $L_i$ uses at
least $t$ rows. Then Eq.~\eqref{upper:block-phase} satisfies
\begin{equation}
 \max_{x\ne0}|a_x|\le \exp[-\pi^2t/(8b^2)] .
 \label{upper:beta}
\end{equation}
\end{proposition}

\begin{proof}
Because $p(x,y,z)$ factors over the independent registers $y$ and
$z_1,\dots,z_v$, the zero-return amplitude in
Eq.~\eqref{upper:zero-amplitude} factors as
\begin{equation}
 a_x=\mathbb E_y\bigl[(-1)^{\sum_i x_i L_i(y)}\bigr]
      \prod_{j=1}^v\frac{1+e^{i\theta w_j(x)}}{2} .
\end{equation}
The expectation over $y$ vanishes unless $x$ selects a linear dependency
among the $L_i$ (a codeword of the sparse parity code). For any nonempty
dependency, the hypothesis gives $\sum_{j=1}^v w_j(x)=|x|\ge t$.
Since $0\le \theta w_j(x)/2\le \pi/2$, the $j$-th block factor has
magnitude $\bigl|\tfrac{1}{2}(1+e^{i\theta w_j(x)})\bigr|=\cos(\theta w_j(x)/2)$.
For $0\le u<\pi/2$, integrating $\tan h\ge h$ gives
$-\log\cos u=\int_0^u\tan h\,dh\ge u^2/2$, and at $u=\pi/2$ the factor
vanishes outright. Multiplying across all $v$ blocks therefore yields
\begin{equation}
 |a_x|\le\exp\!\left(-\frac{\theta^2}{8}\sum_{j=1}^v w_j(x)^2\right)
       \le\exp[-\theta^2t/8]
       =\exp[-\pi^2 t/(8b^2)],
\end{equation}
where the second inequality uses $w_j(x)^2\ge w_j(x)$ for integer
weights $w_j(x)$.
\end{proof}

\subsection{Arity count, exact seed OR, and depth schedule}
\label{upper:constants}

With the return-amplitude bound in hand, we now implement the
compression unitary $A=H_KPH_K$ using native fanout and one-qubit gates,
exploit gate cancellations to obtain the leading arity coefficient $14$,
and pair $A$ with an exact constant-depth seed OR.

\begin{proposition}[Explicit arity bound]
\label{upper:arity-constant}
Let $C(k)$ be the arity of an exact clean OR on $k=m+v$ seed bits.
The oracle constructed from Eq.~\eqref{upper:block-phase} has arity
\begin{equation}
 S(n)\le14n+10(m+v)+C(k).
 \label{upper:finite-arity}
\end{equation}
It uses the seed and the workspace of the seed OR. Its additional
depth beyond the seed OR is bounded by an absolute constant.
\end{proposition}

\begin{figure}[t!]
\centering
\begingroup%
\definecolor{ubInk}{HTML}{14212C}%
\definecolor{ubBlue}{HTML}{125887}%
\definecolor{ubOrange}{HTML}{AC4A0B}%
\definecolor{ubGreen}{HTML}{006B53}%
\definecolor{ubRed}{HTML}{B62535}%
\definecolor{ubRule}{HTML}{BDC7CE}%
\begin{tikzpicture}[
  x=1pt,y=-1pt,inner sep=0pt,outer sep=0pt,line cap=round,line join=round,
  font=\footnotesize,text=ubInk,
  framebox/.style={draw=ubRule,rounded corners=4pt,line width=.55pt},
  heading/.style={font=\small\bfseries,anchor=west,text=black},
  wire/.style={line width=.72pt,draw=#1},
  gate/.style={rounded corners=2.2pt,draw=#1,fill=#1!10,
     text=#1,line width=.7pt,minimum width=18pt,minimum height=17pt},
  cancelgate/.style={rounded corners=2.2pt,draw=ubRed!75,fill=ubRed!7,
     densely dashed,text=ubRed!85,line width=.65pt,minimum width=18pt,minimum height=17pt},
  ctrl/.style={circle,fill=#1,inner sep=0pt,minimum size=4.6pt}
]
\draw[framebox] (0,0) rectangle (464,162);
\node[heading] at (10,12) {(a) Simplified oracle circuit};
\node[anchor=east,font=\scriptsize] at (454,12) {Total arity $\le 14n+10(m+v)+C(k)$};

\foreach \y/\col/\inlabel in {52/ubInk/{|x\rangle}, 80/ubBlue/{y\colon |0^m\rangle}, 106/ubOrange/{z\colon |0^v\rangle}, 130/ubGreen/{|r\rangle}}{
  \draw[wire=\col] (48,\y)--(454,\y);
  \node[anchor=east,text=\col] at (44,\y) {$\inlabel$};
}
\foreach \y/\lab/\col in {52/n/ubInk, 80/m/ubBlue, 106/v/ubOrange}{
  \draw[wire=\col] (60,\y+3)--(64,\y-3);
  \node[text=\col,font=\scriptsize] at (62,\y-7.5) {$\lab$};
}

\foreach \xk in {93, 227, 285, 419}{
  \begin{scope}
    \clip[rounded corners=2.2pt] (\xk-9.5,71) rectangle (\xk+9.5,115);
    \fill[ubBlue!10] (\xk-9.5,71) rectangle (\xk+9.5,93);
    \fill[ubOrange!11] (\xk-9.5,93) rectangle (\xk+9.5,115);
  \end{scope}
  \draw[draw=ubInk!80,rounded corners=2.2pt,line width=.68pt]
    (\xk-9.5,71) rectangle (\xk+9.5,115);
  \node[text=ubInk] at (\xk,93) {$H_K$};
}

\foreach \xw/\wlab in {123/W, 389/{W^\dagger}}{
  \draw[wire=ubOrange] (\xw,60.5)--(\xw,76.5);
  \draw[wire=ubOrange] (\xw,76.5) arc[start angle=90,end angle=-90,radius=3.5pt];
  \draw[wire=ubOrange] (\xw,83.5)--(\xw,100.5);
  \node[gate=ubOrange,minimum width=21pt] at (\xw,52) {$\wlab$};
  \node[gate=ubOrange,minimum width=18pt,minimum height=11pt] at (\xw,106) {};
  \fill[ubOrange] (\xw,106) circle[radius=1.8pt];
}

\foreach \xh in {152, 360}{
  \node[gate=ubInk,minimum width=19pt] at (\xh,52) {$H_X$};
}

\foreach \xf/\flab in {179/\mathcal{F}, 333/{\mathcal{F}^\dagger}}{
  \draw[wire=ubBlue] (\xf,60.5)--(\xf,80);
  \node[ctrl=ubBlue] at (\xf,80) {};
  \node[gate=ubBlue,minimum width=19pt] at (\xf,52) {$\flab$};
}

\foreach \xc in {204, 308}{
  \node[cancelgate] at (\xc,52) {$H_X$};
  \draw[draw=ubRed!80,line width=.65pt] (\xc-7,58)--(\xc+7,46);
}
\draw[draw=ubRed!80,densely dashed,line width=.65pt]
  (204,43.5)--(204,35)--(308,35)--(308,43.5);
\node[text=ubRed,font=\scriptsize] at (256,27.5)
  {inner $H_X$ pair cancels ($H_X^2=I$)};

\draw[wire=ubGreen] (256,115)--(256,130);
\node[gate=ubGreen,minimum width=24pt,minimum height=44pt] at (256,93) {$R$};
\draw[draw=ubGreen,fill=white,line width=.8pt] (256,130) circle[radius=4.2pt];
\draw[draw=ubGreen,line width=.8pt] (251.8,130)--(260.2,130) (256,125.8)--(256,134.2);

\draw[draw=ubRule!80,line width=.45pt] (10,143)--(454,143);
\node[font=\scriptsize,text=ubInk] at (232,152.5) {%
  \textcolor{ubOrange}{$W,W^\dagger$}: $6n{+}6v$\quad$\cdot$\quad%
  \textcolor{ubBlue}{$\mathcal{F},\mathcal{F}^\dagger$}: $\le 6n{+}6m$\quad$\cdot$\quad%
  $H_X$ ($\times2$): $2n$\quad$\cdot$\quad%
  $H_K$ ($\times4$): $4(m{+}v)$\quad$\cdot$\quad%
  \textcolor{ubGreen}{$R$}: $C(k)$%
};

\draw[framebox] (0,170) rectangle (236,278);
\node[heading] at (10,182) {(b) Block-phase $W=D_X P_B$ (block $j$)};

\draw[wire=ubInk] (38,210)--(226,210);
\node[anchor=east,text=ubInk] at (34,210) {$|x_{B_j}\rangle$};
\draw[wire=ubInk] (48,213)--(52,207);
\node[text=ubInk,font=\scriptsize] at (50,202.5) {$d_j$};

\draw[wire=ubOrange] (38,240)--(226,240);
\node[anchor=east,text=ubOrange] at (34,240) {$|z_j\rangle$};

\draw[wire=ubOrange] (74,218.5)--(74,240);
\node[ctrl=ubOrange] at (74,240) {};
\node[gate=ubOrange,minimum width=18pt] at (74,210) {$F_j$};

\node[gate=ubOrange,minimum width=44pt,font=\scriptsize] at (117,210) {$Z(-\theta/2)$};
\node[text=ubOrange,font=\scriptsize] at (117,196.5) {on each bit};

\draw[wire=ubOrange] (160,218.5)--(160,240);
\node[ctrl=ubOrange] at (160,240) {};
\node[gate=ubOrange,minimum width=18pt] at (160,210) {$F_j$};

\node[gate=ubOrange,minimum width=40pt,font=\scriptsize] at (200,240) {$Z(d_j\theta/2)$};

\node[anchor=west,font=\scriptsize,text=ubInk] at (10,259.5)
  {Across $v$ blocks: arity $3n{+}3v$.};
\node[anchor=west,font=\scriptsize,text=ubInk] at (10,269.5)
  {$D_X$ on $x$ commutes past $P_L,R$ and cancels.};

\draw[framebox] (244,170) rectangle (464,278);
\node[heading] at (254,182) {(c) Parity-check fanouts $\mathcal{F}$};

\draw[wire=ubInk] (278,210)--(454,210);
\node[anchor=east,text=ubInk] at (274,210) {$|x\rangle$};
\draw[wire=ubInk] (288,213)--(292,207);
\node[text=ubInk,font=\scriptsize] at (290,202.5) {$n$};

\draw[wire=ubBlue] (278,240)--(454,240);
\node[anchor=east,text=ubBlue] at (274,240) {$|y\rangle$};
\draw[wire=ubBlue] (288,243)--(292,237);
\node[text=ubBlue,font=\scriptsize] at (290,232.5) {$m$};

\foreach \xfl/\flbl/\nlbl in {326/{F^{(1)}}/{a_i}, 376/{F^{(2)}}/{b_i}, 426/{F^{(3)}}/{c_i}}{
  \draw[wire=ubBlue] (\xfl,218.5)--(\xfl,240);
  \node[ctrl=ubBlue] at (\xfl,240) {};
  \node[gate=ubBlue,minimum width=26pt] at (\xfl,210) {$\flbl$};
  \node[text=ubBlue,font=\scriptsize] at (\xfl,196.5) {$\nlbl$};
}

\node[anchor=west,font=\scriptsize,text=ubInk] at (254,259.5)
  {3 disjoint fanout layers: arity $\le 3n{+}3m$.};
\node[anchor=west,font=\scriptsize,text=ubInk] at (254,269.5)
  {Conjugating by $H_X$ gives CZs: $P_L=H_X\mathcal{F}H_X$.};
\end{tikzpicture}%
\endgroup%
\caption{Explicit constant-depth circuit realizing the arity bound of Proposition~\ref{upper:arity-constant}.
\textbf{(a)}~Simplified oracle circuit of Eq.~\eqref{upper:cancelled-circuit} (read chronologically left to right) on the data register $x$, parity seed $y$, block-weight probes $z$, and answer qubit $r$, showing the cancellation of the inner $H_X$ pair across $H_K R H_K$ and the per-component arity tally.
\textbf{(b)}~Implementation of the block-phase unitary $W=D_X P_B$ on block $j$ of size $d_j$ using two fanouts $F_j$ and one-qubit dyadic rotations.
\textbf{(c)}~Implementation of $\mathcal F$ as three disjoint fanout layers for the ordered neighbor positions $(a_i,b_i,c_i)$, which $H_X$ conjugation converts into CZ gates implementing $P_L=H_X\mathcal F H_X$.}
\label{fig:prop55-circuit}
\end{figure}
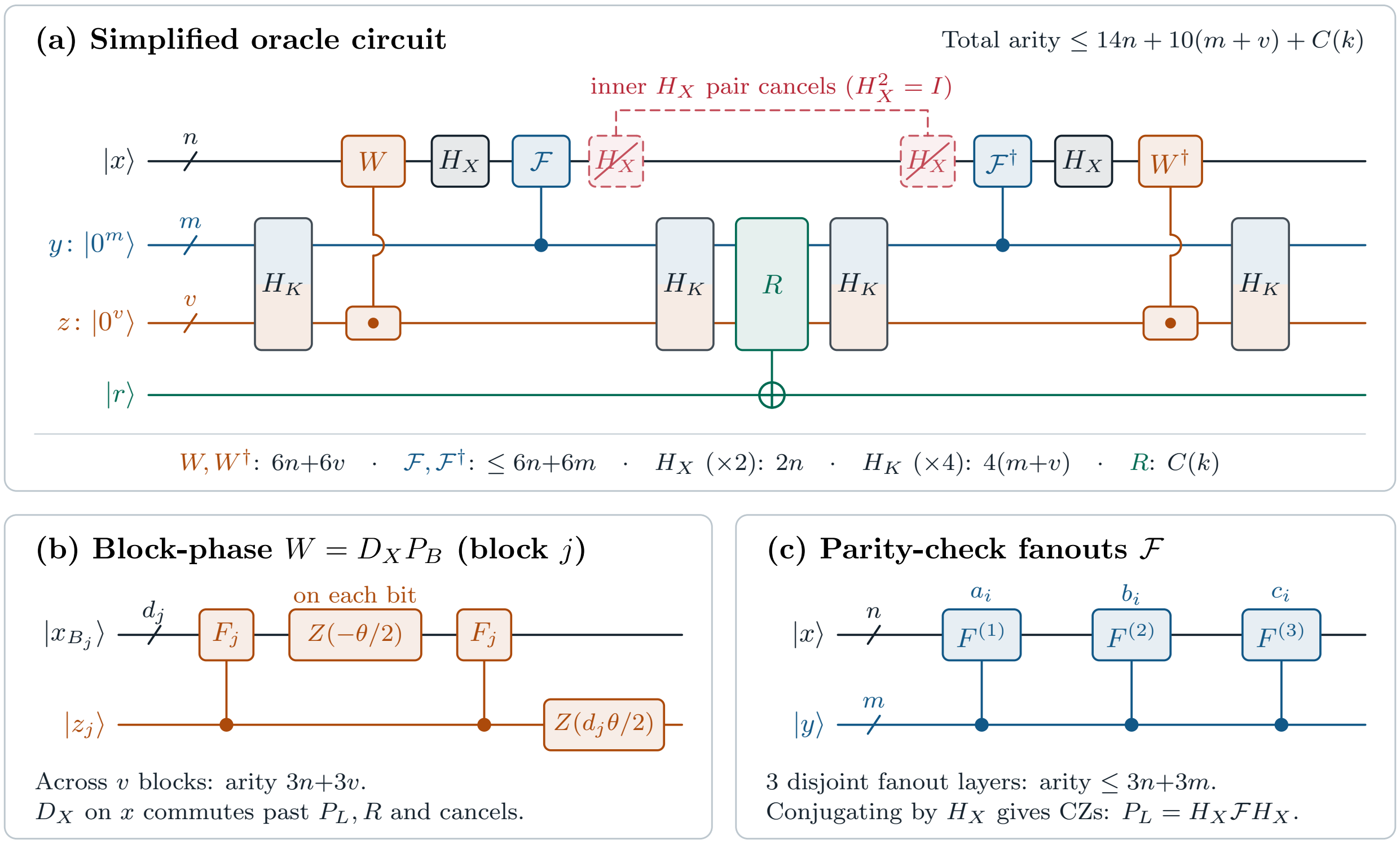

\begin{proof}
Factor the diagonal phase gate as $P=P_L P_B$, where $P_L$ applies the
parity sign $(-1)^{\sum_i x_i L_i(y)}$ and $P_B$ applies the block phase
$\exp(i\theta\sum_j z_j w_j(x))$. As illustrated in
Fig.~\ref{fig:prop55-circuit}(c), we realize $P_L=H_X\mathcal F H_X$ by
grouping the CNOTs from check qubits $y_\ell$ to their assigned data
bits into three layers $\mathcal F$ (one for each neighbor position
$a_i,b_i,c_i$), so each layer consists of disjoint fanouts of total
arity at most $n+m$ (at most $3n+3m$ for $\mathcal F$) and conjugation
by the data Hadamard layer $H_X$ turns every CNOT into a CZ gate.

For $P_B$, run the four-step block circuit of
Fig.~\ref{fig:prop55-circuit}(b) in parallel across all $v$ blocks: on
block $j$, fan out $z_j$ onto the $d_j$ data qubits via $F_j$, apply
$Z(-\theta/2)$ to each data qubit, uncompute with $F_j$, and apply
$Z(d_j\theta/2)$ to $z_j$. This restores the data qubits while applying
to each bit $(x,z_j)$ the net phase exponent
\begin{equation}
 \frac{\theta}{2}\bigl(z_j-(x\oplus z_j)\bigr)
 =\frac{\theta}{2}(2xz_j-x)
 =\theta x z_j-\frac{\theta}{2}x,
\end{equation}
so the parallel blocks implement $W=D_X P_B$, where
$D_X=\exp(-i\theta\sum_i x_i/2)$ acts only on the data register. Across
all blocks, the two fanout layers ($2n+2v$) and one-qubit rotations
($n+v$) give total arity $3n+3v$, and since each $d_j$ is a power of two
at most $b$, every control gate $Z(d_j\theta/2)=Z(\pi d_j/(2b))$ is an
allowed dyadic phase gate.

Now define $A'=H_K P_L W H_K = D_X A$ (using that $D_X$ and $P_L$ are
diagonal and commute). Because $D_X$ acts only on $x$ while $R$ acts
only on $(y,z,r)$, $D_X$ cancels across $R$:
$A'^\dagger R A'=A^\dagger D_X^\dagger R D_X A=A^\dagger R A$.
Expanding $P_L=H_X\mathcal F H_X$ likewise leaves an inner $H_X$ layer
on each side of $H_K R H_K$ (Fig.~\ref{fig:prop55-circuit}(a)); these
act only on $x$, commute past $H_K R H_K$, and cancel ($H_X^2=I$),
leaving
\begin{equation}
 H_K W^\dagger H_X\mathcal F^\dagger H_K
 R H_K\mathcal F H_X W H_K .
 \label{upper:cancelled-circuit}
\end{equation}
Summing the arities of the surviving blocks in
Fig.~\ref{fig:prop55-circuit}(a) yields $6n+6v$ for $W$ and $W^\dagger$,
at most $6n+6m$ for $\mathcal F$ and $\mathcal F^\dagger$, $2n$ for the
two $H_X$ layers, $4(m+v)$ for the four $H_K$ layers, and $C(k)$ for
$R$, for a total of $S(n)\le 14n+10(m+v)+C(k)$, proving
Eq.~\eqref{upper:finite-arity}.
\end{proof}

To instantiate the exact seed OR $R$ on $k$ bits, we use the
polynomial-time uniform constant-depth construction of Takahashi and
Tani~\cite[Sec.~3.2]{takahashi2016collapse}, which builds on the exact
weight-compression reduction of H\o yer and \v Spalek~\cite{hoyer2005quantum}
to achieve arity $O(k\lambda_j(k))$ at each fixed recursion level
$j\ge 1$. Computing the Boolean result, copying it to the answer qubit
with a CNOT, and reversing the computation produces the clean oracle $R$
on every seed state. At level one, the H\o yer--\v Spalek exact
compression~\cite{hoyer2005quantum} reduces the $k$-bit input to
$\lceil\log_2(k+1)\rceil$ probes, and Takahashi and
Tani~\cite{takahashi2016collapse} evaluate OR on those probes by
enumerating their $O(k)$ parity subsets. Each additional recursion level
partitions its input into blocks of size at most
$\lceil\log_2(k+1)\rceil$, applies the previous level to all blocks in
parallel, and then applies it to the resulting block answers. Every
rotation in this construction is an exact dyadic gate $Z(\pm\pi/2^h)$
with $h=O(\log(k+1))$, and decomposing controlled rotations into CNOTs
and half-angle rotations increases $h$ by at most one.

\paragraph{Depth at the first recursion level.}
In the arbitrary one-qubit gate model, setting $s=1$ admits an explicit
$46$-layer asymptotic schedule. In Eq.~\eqref{upper:cancelled-circuit}, each side
of $R$ takes at most $9$ layers: two seed Hadamard layers ($H_K$), three
block-phase layers (as the control rotation $Z(d_j\theta/2)$ commutes
with the second fanout and merges into the data-rotation layer), one
data Hadamard layer ($H_X$), and three parity fanout layers
($\mathcal F$), contributing $18$ layers in total. Because
$c=\lambda_1(n)\lambda_2(n)$ makes the seed length
$k=O(n/(\log n\,\log\log n))$, the level-one exact OR of Takahashi and
Tani~\cite{takahashi2016collapse} already contributes $C(k)=O(k\log k)=o(n)$
arity; a direct layer count (combining $8$-layer H\o yer--\v Spalek
weight compression~\cite{hoyer2005quantum}, $12$-layer Fourier parity
evaluation on the $\lceil\log_2(k+1)\rceil$ probes, and $8$-layer
uncomputation) gives at most $28$ layers. Combining the outer $18$
layers with this $28$-layer seed OR gives at most $46$ layers overall
(with the finitely many small lengths below threshold handled directly
by the level-one exact OR; note that the proven girth-based error bound
in Eq.~\eqref{upper:fallback-test} becomes nontrivial only at very large
$n$).

\subsection{Uniform and nonuniform coherent OR bounds}
\label{upper:uniformity}

Combining the phase-to-OR reduction (Lemma~\ref{upper:bias-to-or}), the
block-phase amplitude bound (Proposition~\ref{upper:explicit-bias}), and
the explicit arity count (Proposition~\ref{upper:arity-constant}) with
our uniform large-girth parity map and with the nonuniform three-bit
linear forms of~\cite{mossel2006on} now proves Theorem~\ref{thm:upper}
and Corollary~\ref{thm:nonuniform}.

\begin{proof}[Proof of Theorem~\ref{thm:upper}]
Instantiate Lemma~\ref{upper:greedy-graph} with $c=\lambda_s(n)\lambda_{s+1}(n)$, $m=\lceil n/c\rceil$, and $D=\lceil 6n/m\rceil$ from Eq.~\eqref{upper:parameters}. Since
$c\le b<2c$, Eq.~\eqref{upper:block-count} gives total seed length
$k=m+v=\Theta(n/(L_s(n)L_{s+1}(n)))$. Choosing the level-$s$ exact seed OR of
Takahashi and Tani~\cite{takahashi2016collapse} therefore incurs arity
\begin{equation}
 C(k)=O\!\left(k\lambda_s(k)\right)
     =O\!\left(\frac{n}{L_{s+1}(n)}\right)=o(n),
\end{equation}
with workspace at most $C(k)=o(n)$. Substituting $m+v=o(n)$ and
$C(k)=o(n)$ into Proposition~\ref{upper:arity-constant} yields
$S(n)\le 14n+o(n)$ and $o(n)$ fresh workspace at constant depth.

For the coherent error, Eq.~\eqref{upper:t-growth} gives
$\log t=(\tfrac12\log 2+o(1))\log n/L_{s+1}(n)$, while
$\log b=(1+o(1))L_{s+1}(n)$. Because $L_{s+1}(n)^2=o(\log n)$ for every fixed
$s\ge 1$, the ratio $t/b^2$ satisfies $\log(t/b^2)=(1-o(1))\log t$.
Combining Lemma~\ref{upper:bias-to-or}, Lemma~\ref{upper:dependency}, and
Proposition~\ref{upper:explicit-bias} gives coherent error
$2\max_{x\ne 0}|a_x|\le 2\exp[-\pi^2 t/(8b^2)]$, establishing
Eq.~\eqref{eq:headline-uniform}.

Both the greedy graph and the dyadic block partition are computable in
deterministic polynomial time, yielding explicit layer assignments and
dyadic phase exponents of at most $1+\log_2 b$. To guarantee coherent
error at most $n^{-a}$ for a prescribed positive integer $a$ at every
input length $n\ge 1$, observe that the integer condition
\begin{equation}
 t\ge 8b^2(a\lceil\log_2 n\rceil+1)
 \label{upper:fallback-test}
\end{equation}
implies $2\exp[-\pi^2t/(8b^2)]\le 2^{1-(a\lceil\log_2 n\rceil+1)}\le n^{-a}$
(using $\pi^2/8>1>\ln 2$). Since $\log(t/b^2)=\omega(\log\log n)$ implies
$t/(b^2\log n)\to\infty$, both Eq.~\eqref{upper:graph-guard} and
Eq.~\eqref{upper:fallback-test} hold for all sufficiently large $n$. At
the finitely many remaining input lengths, the compiler falls back to a
dyadic exact clean OR directly (and a single CNOT for $n=1$).
\end{proof}

\begin{proof}[Proof of Corollary~\ref{thm:nonuniform}]
Replace the large-girth parity forms $L_i$ by the nonuniform three-bit
linear forms from~\cite[Sec.~5 and Lemma~16]{mossel2006on} (author
version of Mossel, Shpilka, and Trevisan): for every integer
$c=o(\sqrt m/(\log m)^{3/4})$ and sufficiently large $m$, there exists a
$cm\times m$ binary matrix of row weight $3$ in which every set of fewer
than $m/(4e^2c^2)$ rows is linearly independent over $\F_2$.
Taking $c=\lambda_s(n)$ and $m=\lceil n/c\rceil$ ensures $cm\ge n$ and
$c=O(\log m)=o(\sqrt m/(\log m)^{3/4})$, so the lemma applies for all
sufficiently large $n$. Keeping the first $n$ linear forms cannot create
new dependencies, so every nonempty dependency has weight at least
$t=\lceil m/(4e^2c^2)\rceil=\Omega(m/c^2)$.
Proposition~\ref{upper:explicit-bias} (with $b=2^{\lceil\log_2 c\rceil}=\Theta(c)$) then yields
\begin{equation}
 \max_{x\ne 0}|a_x|\le\exp[-\Omega(m/c^4)]
       =\exp[-\Omega(n/L_s(n)^5)],
\end{equation}
and Lemma~\ref{upper:bias-to-or} doubles this bound for coherent error.
Using the same block partition ($k=m+v=\Theta(n/L_s(n))$) and the
level-$(s+1)$ exact seed OR of~\cite{takahashi2016collapse} gives
$C(k)=O(k\lambda_{s+1}(k))=O(nL_{s+1}(n)/L_s(n))=o(n)$, yielding total
arity $14n+o(n)$ and $o(n)$ fresh workspace (with exact clean OR at the
finitely many lengths below threshold).
\end{proof}

\section{Discussion and open problems}\label{sec:discussion}

Our results establish a separation between exact and approximate
constant-depth implementations of $n$-qubit multi-controlled Toffoli
gates (equivalently, $\OR_n$) at linear total gate arity in the
$\mathrm{QNC}_f^0$ model of arbitrary one-qubit gates, CNOTs, and
unbounded fanout. Exact computation and exponentially accurate
approximation ($2^{-\Omega(n)}$) both require superlinear total gate
arity at every fixed depth, even for unitary Boolean evaluation leaving
arbitrary garbage and using unrestricted clean ancillas
(Theorem~\ref{thm:lower}). Because disjoint gate supports imply
$Q \le S \le QD$ for active width $Q$ and depth $D$, the same
obstruction forces superlinear workspace and superlinear spacetime
volume. Conversely, negligible (superpolynomially small) coherent error
is achievable with linear total gate arity, $o(n)$ fresh workspace, and
approximately clean uncomputation (Theorems~\ref{thm:upper}
and~\ref{thm:bell}, and Corollary~\ref{thm:nonuniform}). Since superpolynomially small coherent
error supports polynomially many coherent applications inside a larger
quantum algorithm with negligible accumulated error, parallelizing
multi-controlled Toffoli gates to constant depth is possible at
algorithmically relevant accuracies without an asymptotic increase in
total gate arity or spacetime volume.

Our work also opens up many interesting directions across circuit complexity and practical realizations of low-depth, parallel quantum computation.

\subsection{Circuit complexity of parallel quantum computation}

\paragraph{Understanding the cost of parallelization.}
Recent work has demonstrated the considerable computational power of
constant-depth quantum circuits with fanout, from exact arithmetic and
threshold circuits~\cite{hoyer2005quantum,takahashi2016collapse} to
constant-depth synthesis of arbitrary
unitaries~\cite{nehoran2026all,cao2026mid} and exact flattening of
shallow Clifford+$T$ circuits~\cite{folkertsma2026shallow}. Much less is
understood about the resource overhead of achieving constant depth. Our
results illustrate how restricting circuit size to be linear reveals
qualitative separations across accuracy regimes and across constant-depth
models whose polynomial-size classes coincide (such as
$\mathrm{QNC}_f^0 = \mathrm{QAC}_f^0$~\cite{takahashi2016collapse}).

Two natural questions remain for $\OR_n$ itself. For exact computation,
our depth induction yields an explicit inverse-Ackermann-type lower bound
at each fixed depth $D$ (such as $\Omega(n\log^* n)$ at depth $2$),
paralleling classical bounded-depth wire lower bounds~\cite{chandra1985unbounded,dolev1983superconcentrators,pudlak1994communication,gal2013tight};
it would be interesting to further sharpen this size--depth tradeoff
against the $O(n\log^{(s)} n)$ upper bounds of~\cite{takahashi2016collapse}.
For linear-size approximation, Theorem~\ref{thm:lower} and
Corollary~\ref{thm:nonuniform} pin down the optimal error exponent
$-\log\epsilon$ between $\Omega(n/L_s(n)^5)$ and $o(n)$; by the
hypergraph Moore bound~\cite{feige2008small,guruswami2022algorithms,hsieh2023simple,bandeira2026hypergraph,schmidhuber2026spectral},
three-bit linear forms already hit an $O((m/c^2)\log c)$ minimum-distance
barrier, so Corollary~\ref{thm:nonuniform} is near-optimal within our
distance-based analysis (Proposition~\ref{upper:explicit-bias}). Closing
the remaining gap therefore involves matching~\cite{mossel2006on}
uniformly at arity $14n$ and either exploiting the block-weight
distribution of dependencies beyond minimum distance or moving to
different local tests toward $2^{-\Omega(n)}$ (cf.~\cite{applebaum2008on}).

\paragraph{Generalization to other Boolean functions.}
More broadly, which Boolean functions admit constant-depth, linear-size
quantum circuits, and how does this classification depend on accuracy?
Whenever an $N$-bit Boolean function contains $\OR_r$ (or
$\mathrm{NOR}_r$ or $\mathrm{AND}_r$) on $r=\Omega(N)$ variables as a
restriction up to input or output negations, Theorem~\ref{thm:lower}
immediately implies $\omega(N)$ exact and $2^{-\Omega(N)}$-error total
arity at every fixed depth. Representative examples (including many
primitives cataloged in~\cite[Table~1]{gosset2025multi}) are threshold
functions $\mathrm{wt}(x)\ge t$ (fixing $t-1$ ones gives $\OR_{n-t+1}$
and fixing $n-t$ zeros gives $\mathrm{AND}_t$, so the larger choice
leaves at least $(n+1)/2$ variables, including for majority),
high-codimension linear-code membership ($\operatorname{rank}(H)=\Theta(N)$),
matrix row equality, binary matrix rank-one testing for $n,m\ge 2$
(fixing the first row and column to zero except for their shared entry
$M_{1,1}=1$ reduces rank-one testing to $\mathrm{NOR}_{(n-1)(m-1)}$),
and the high carry bit of increment and addition as well as greater-than.

Two of these problems inherit matching constant-depth, linear-arity
coherent upper bounds from Theorem~\ref{thm:upper}, exhibiting the same
size--accuracy separation as $\OR_n$: for \emph{bounded-degree LDPC code
membership} ($\operatorname{rank}(H)=\Theta(n)$), computing the syndrome
$Hx$ in $O(1)$ depth and $O(n)$ CNOT arity, applying
Theorem~\ref{thm:upper}, negating the answer, and uncomputing the
syndrome gives $O(n)$ total arity and workspace at superpolynomially
small error; for \emph{matrix row equality} on $M\in\{0,1\}^{n\times m}$
($N=nm$, $n\ge 2$), comparing rows against the first via one layer of
$m$ disjoint fanouts, applying Theorem~\ref{thm:upper} to the $(n-1)m$
differences, negating the answer, and reversing the comparison fanouts
gives arity at most $2N+14(n-1)m+o(N)$ and $o(N)$ fresh workspace.
Extending linear-arity, constant-depth coherent approximations to
further primitives such as general threshold functions, rank-one
testing, and arithmetic remains open. Finally, this constant-depth
spacetime perspective complements the approximate $T$-count
classification of Gosset, Kothari, and Zhang~\cite{gosset2025multi},
whose mixed-unitary Clifford+$T$ circuits use classical randomness to
achieve $O(\log(1/\epsilon))$ $T$ gates in diamond distance (whereas our
coherent unitaries still require $\Omega(n)$ $T$ gates when compiled
unitarily into Clifford+$T$, by the unitary $T$-count lower bound
of~\cite{gosset2025multi}); moreover, Corollary~\ref{lower:mixed}
shows that our exponential obstruction extends immediately to classical
mixtures of fixed-depth, linear-size (or expected linear-size) unitary
evaluators.

\subsection{Practical resource tradeoffs}

\paragraph{Improving quantitative resource bounds.}
Beyond asymptotic linear scaling, achieving small leading size
coefficients at moderate circuit depths is central to practical utility.
Our two constructions already illustrate a pronounced tradeoff among
size, depth, and accuracy: the block-weight construction of
Theorem~\ref{thm:upper} achieves leading arity coefficient $14$ with an
explicit $46$-layer asymptotic schedule at $s=1$ and strong superpolynomial error
decay, whereas the Bell-pair construction of Theorem~\ref{thm:bell}
pushes the leading coefficient arbitrarily close to $9.5$ at the expense
of substantially larger depth $O(1+\eta^{-2})$ and the weaker coherent
error bound $\exp[-\Omega((\log n)^2)]$. Mapping out the achievable
frontier among total gate arity, depth, workspace, and accuracy, as well
as proving tight constant-factor lower bounds on the optimal leading
arity coefficient, remains an important open problem.

\paragraph{Optimizing for finite problem sizes.}
Our upper-bound constructions and schedule layer counts are asymptotic
guarantees whose proven girth-based error bounds become nontrivial only
at very large $n$, targeting far stronger scaling regimes than concrete
algorithmic applications require.
At fixed input sizes $n$ (for example, tens to thousands of controls in
amplitude amplification or qubitization reflections) and fixed target
accuracies $\epsilon$, tailoring the sparse parity checks, block-weight
phases, and seed OR directly to $(n,\epsilon)$ could substantially lower
both gate counts and depth. It is likewise worth investigating whether
allowing modest depth growth (such as small polylogarithmic or
sublogarithmic depth) or additional clean workspace yields much smaller
total resource requirements. Finally, meaningful comparisons with
conventional $O(\log n)$-depth multi-controlled Toffoli
decompositions~\cite{barenco1995elementary,nie2024quantum,khattar2024rise}
will require realistic architectural resource models that account for
single-qubit rotation synthesis: naively compiling the $\Theta(n)$
dyadic $Z(\pm\pi/2^j)$ rotations into a fixed finite gate set such as
Clifford+$T$ to accuracy $n^{-\omega(1)}$ adds an $\omega(\log n)$ gate
factor per rotation, leaving open whether superpolynomial accuracy at
constant depth and linear arity survives over a fixed finite gate set
(for example, by batching the identical $Z(-\theta/2)$ data rotations).

\subsection{Implications for fault-tolerant quantum computation}

\paragraph{Opportunities for reducing spacetime overhead through parallelization.}
A primary practical motivation for linear-size parallelization is that
exposing spatial parallelism in a quantum circuit can open new avenues
for reducing the physical spacetime overhead of quantum error
correction. Many fault-tolerant schemes benefit from batching logical
operations across many qubits simultaneously, amortizing the cost of
resource-state preparation, code-block routing, or high-rate logical
operations across the batch. Parallelizing key subroutines to constant
depth without an asymptotic increase in circuit size can expose such
batching opportunities inside a single run of a quantum algorithm, even
when independent parallel algorithmic instances are unavailable.

\paragraph{Exploiting the structure of parallel circuits.}
Our constructions exhibit regular parallel structure that aligns
naturally with batched fault-tolerant execution. In
Theorem~\ref{thm:upper}, all non-Clifford rotations on the $n$ data
qubits in the main compression layer consist of identical small-angle
$Z(\pm\theta/2)$ gates applied simultaneously in parallel (with only
$v=o(n)$ probe rotations $Z(\pi d_j/(2b))$ that may be non-Clifford),
interleaved with uniform Hadamard layers and layers of disjoint fanout
gates.
Recent fault-tolerant protocols demonstrate how batching logical
operations across multiple code blocks or symmetry orbits amortizes
logical spacetime overhead~\cite{xu2025batched,zheng2025high,maskara2026efficient,golowich2025constant,tan2025single}. Investigating
whether the uniform parallel layers of our circuits admit efficient
collective implementations within these frameworks, and determining when
the resulting amortization gains outweigh the auxiliary costs of
parallelization, both in the logical circuit and in error correction, is
a promising direction.

More broadly, these tradeoffs motivate co-designing quantum algorithms
and fault-tolerant protocols jointly with physical spacetime volume as
the primary figure of merit. Determining whether restructuring quantum
computations to expose linear-size spatial parallelism can
systematically lower the end-to-end cost of fault-tolerant quantum
computation remains an exciting direction for future work.

\appendix
\section{A smaller arity coefficient using Bell pairs}
\label{app:bell}

We now prove Theorem~\ref{thm:bell}. As in Section~\ref{upper:section},
we reduce $\OR$ to a smaller register of check qubits. The checks should
return to zero on the all-zero input and have small amplitude to return
to zero on every other input. To reduce the leading arity coefficient
from $14$ to below $10$, we use a single two-target fanout per tested
input qubit in each pass. One target accumulates a parity check, while
the other belongs to a block of Bell pairs.

The overlap of a block of Bell pairs with its initial state equals the
normalized trace of the operator applied to the active halves. Thus
the block detects any nontrivial Pauli string. We assign a distinct
nonidentity Pauli string to each input position in the block. For a
computational basis input, call a position selected if its bit is $1$.
The block then tests the ordered product of the selected strings.
One or two selected positions always give a nontrivial product, but
larger sets can multiply to the identity up to phase. We break these
cancellations by slightly rotating the Pauli axes by different amounts
at different positions.

To see how the local tests combine, represent each tested input qubit
by an edge joining its parity check to its Bell block. An odd number
of selected edges at a parity check or a single selected edge at a Bell
block makes the joint zero-return amplitude vanish. Otherwise, every
vertex incident to a selected edge has selected degree at least two.
For a nonzero input these edges must therefore contain a cycle.
We choose the graph to have girth $g=\Omega_h(\log n)$. If at least
$g/4$ Bell blocks have selected degree two, their small return
amplitudes multiply to give strong suppression. Otherwise, pairing the
selected edges at each parity check yields a graph on the Bell blocks
whose degree-two paths can be contracted to leave a multigraph of
minimum degree three and girth greater than $g/4$. This forces
$n^{\Omega_h(1)}$ blocks to participate, amplifying the weaker
suppression from the rotations. In both cases the joint return amplitude
has magnitude at most $\exp[-\Omega_h((\log n)^2)]$. Borrowing the check
registers coherently from the remaining input qubits then preserves
$o(n)$ fresh workspace.

\subsection{Single-block Bell-pair test and trace bounds}
\label{bell:test}

Consider a block $B$ of $2h$ Bell pairs serving $p=4h^2$ input positions,
where $h\ge 2$ is a fixed integer. Prepare $\ket{\Phi^+}^{\otimes 2h}$
and designate one half of each pair as active, leaving the other half
untouched as a reference. Let $U_B(x)$ be the time-ordered product of
the operators $P_j$ applied to the active halves at the selected
positions $j$. After undoing the Bell-pair preparation, the amplitude
for the block to return to $\ket{0^{4h}}$ is
\begin{equation}
 \bra{\Phi^+}^{\otimes 2h}\bigl(U_B(x)\otimes I\bigr)\ket{\Phi^+}^{\otimes 2h}
 = 2^{-2h}\Tr\bigl(U_B(x)\bigr) .
 \label{bell:trace-identity}
\end{equation}
For unperturbed Pauli strings this trace vanishes unless the product
is proportional to the identity. For example, the two strings
$X_1Z_2$ and $Y_1Z_2$ applied in this order give $-iZ_1$. The strings
$X_1Z_2Z_3$ and $Y_1Z_2Z_3$ give the same product in this order,
so all four together give $-I$ and the block returns to zero with
certainty. Each active site is addressed $2h$ times across the block;
ordering the $2h$ addresses of each site by a per-site index
$a(j)\in\{1,\dots,2h\}$, we perturb the axis at position $j$ by
$\delta 2^{-a(j)}$. The largest selected perturbation on each site
exceeds the sum of all smaller ones, so the rotations cannot cancel
exactly even when their signs change. As shown in
Lemma~\ref{bell:trace-lemma}, the return amplitude remains zero for one
selected position, has magnitude below $\delta$ for two, and has
magnitude at most $1-\Omega_h(\delta^2)$ for any nonempty selection.

We generate the distinct strings by changing the basis between fanouts.
Divide the active halves into $h$ left and $h$ right qubits. Since
$\mathrm{CZ}_{uv}X_u\mathrm{CZ}_{uv}=X_u Z_v$, adding a neighbor to
$u$ changes the effective Pauli string even when the next fanout
targets the same physical qubit. We visit the $h^2$ left--right pairs
$(l,r')$ in lexicographic order. At each visit, we add edge $(l,r')$ to a growing
bipartite graph $G$ on the active qubits and address $l$ twice followed
by $r'$ twice ($4h^2=p$ positions in total, with each site addressed
$2h$ times). Position
$j\in\{1,\dots,p\}$ receives angle $\theta_j=\alpha_j+\delta 2^{-a(j)}$ for
$0<\delta\le 1/4$, where $a(j)\in\{1,\dots,2h\}$ is its address index at
its active site $u$, and the base angle is $\alpha_j=0$ on the first
address of a site within its pair ($X$) and $\alpha_j=\pi/2$ on the
second ($Y$). When input qubit $j$ is in state $\ket{1}$, the effective operator on the
active halves at site $u$ is
\begin{equation}
 P_j = (\cos\theta_j\, X_u+\sin\theta_j\,Y_u)
       \prod_{v\in N_G(u)} Z_v ,
 \label{bell:port}
\end{equation}
where $N_G(u)$ is the neighborhood of $u$ in the current graph $G$. As
shown next, maintaining a running basis transformation lets every four
input qubits share just one CNOT and five one-qubit gates of overhead, so
the per-input cost is $3$ (for the two-target fanout) plus $7/4$ (for
the basis updates), i.e., $19/4$ per pass and $9.5$ across both passes.

\begin{lemma}[Single-block Bell-pair test implementation]
\label{bell:circuit-lemma}
Fix $h\ge 2$ and $0<\delta\le 1/4$, and suppose $p=4h^2$ input qubits
address a single block $B$ of $4h$ check qubits in sequential positions
$j=1,\dots,p$, each applying a controlled $X_u$ on the active site $u$
assigned to position $j$. There is an explicit circuit on the block
(interleaved with the $p$ input-controlled fanouts) that acts as the identity when
all $p$ input qubits are in $\ket{0}$, returns $\ket{0^{4h}}$ to $\ket{0^{4h}}$
with amplitude $2^{-2h}\Tr(U_B(x))$ where $U_B(x)$ is the time-ordered
product of $P_j$ in Eq.~\eqref{bell:port} over active positions $j$,
and uses at most $7h^2+23h+4$ gate arity beyond the $p$ input-controlled fanouts
and at most $10h^2+2h+8$ layers in total (including the $p$ fanout
layers).
\end{lemma}

\begin{proof}
To convert each native fanout target $X_u$ into Eq.~\eqref{bell:port},
maintain a basis-change unitary $K=L H_R C_G$ on the active qubits for
the zero input, where $C_G$ is the product of CZ gates on $G$, $H_R$
applies Hadamards to all $h$ right sites, and $L$ is a product of
single-qubit gates. Conjugation by $C_G$ converts a single-qubit $X_u$
into a multi-qubit Pauli string, allowing a single fanout target to
produce a larger Pauli string. Starting from $H_R$ ($G$ empty), between visits the
left factors of $L$ are $Z$ rotations and its right factors are $I$, so
$\mathrm{CNOT}_{l,r'}$ commutes with $L$ and obeys
$\mathrm{CNOT}_{l,r'}H_R=H_R\mathrm{CZ}_{l,r'}$, adding edge $(l,r')$ to
$G$ in one CNOT. Writing $R_z(t)=e^{-itZ/2}$, we update $L_l$ to
$R_z(-\theta_j)$ before each left address and update $L_{r'}$ to
$R_z(-\theta_j)H$ before each right address before restoring $L_{r'}=I$;
each update uses one single-qubit gate and makes the local factor of
$LH_R$ at $u$ equal $R_z(-\theta_j)$, so $K^\dagger X_u K = P_j$. Each
four-position visit therefore uses one CNOT and five one-qubit gates
beyond its four input-controlled fanouts.

After the last visit, undo $L$ and $H_R$, leaving the complete bipartite
operator $C_G$ with sign $(-1)^{(\sum_l x_l)(\sum_{r'} x_{r'})}$. Remove
$C_G$ without extra workspace by computing each side's parity into a
pivot qubit, applying one CZ between the pivots, and uncomputing both
parities ($4(h-1)$ CNOTs and one CZ). Finally, undo Bell-pair
preparation. On the all-zero input all basis updates cancel to the
identity, and Eq.~\eqref{bell:trace-identity} gives return amplitude
$2^{-2h}\Tr(U_B(x))$.

Tallying the block overhead beyond the $p$ input-controlled fanouts gives $7h^2$
for the $h^2$ visits, $12h$ to prepare and decode $2h$ Bell pairs, at
most $3h$ for initial/final right Hadamards and left resets, and
$8(h-1)+4\le 8h+4$ to clear $C_G$ (with the native pivot CZ), totaling
at most $7h^2+23h+4$. For depth, the $h^2$ visits occupy at most
$10h^2$ layers (including their four input-controlled fanout layers), Bell-pair
preparation and decoding take $4$ layers, remaining basis changes take
at most $3$ layers, and clearing $C_G$ takes $2(h-1)+3=2h+1$ layers
(parallel side parities plus a $3$-layer CZ), giving at most
$10h^2+2h+8$ layers in total.
\end{proof}

\begin{lemma}[Single-block perturbed Pauli trace bounds]
\label{bell:trace-lemma}
For any single block $B$, any $0<\delta\le 1/4$, and any nonempty set of
$d\ge 1$ selected positions in $\{1,\dots,p\}$, the ordered product
$U_B$ of the corresponding operators $P_j$ satisfies:
$2^{-2h}\Tr(U_B)=0$ if $d=1$; $|2^{-2h}\Tr(U_B)|<\delta$ if $d=2$; and
for every $d\ge 1$,
\begin{equation}
 \bigl|2^{-2h}\Tr(U_B)\bigr|\le \cos(2^{-2h}\delta)\le \exp(-2^{-4h}\delta^2/2) .
\end{equation}
\end{lemma}

\begin{proof}
At $\delta=0$, all $p$ base operators in Eq.~\eqref{bell:port} are
distinct Paulis up to phase: distinct sites carry their unique $X$ or
$Y$ factor on different qubits, while at a fixed site $u$ the neighbor
set $N_G(u)$ grows strictly at each pair and the two addresses within a
pair use $X_u$ and $Y_u$. Thus $2^{-2h}\Tr(P_j)=0$ for $d=1$. For $d=2$,
distinct base Paulis are Hilbert--Schmidt orthogonal and each $P_j$
differs from its base Pauli by $2\sin(\delta 2^{-a(j)}/2)<\delta 2^{-a(j)}$ in operator norm,
so $|2^{-2h}\Tr(P_{j_1}P_{j_2})|<\delta(2^{-a(j_1)}+2^{-a(j_2)})\le\delta$.

For general $d\ge 1$, each perturbation left-multiplies its base Pauli
by $e^{-i\delta 2^{-a(j)} Z_u}$. Commuting these $Z$-rotations past the
base Paulis only flips signs, leaving a single Pauli times commuting
single-qubit $Z$-rotations of net angle $\Delta_u$ on each site $u$
addressed by at least one selected position. Because each site has $2h$
distinct address indices in $\{1,\dots,2h\}$, the largest selected power
of two at site $u$ exceeds the sum of all smaller ones there by at least
$2^{-2h}$, so every addressed site obeys
$2^{-2h}\delta\le |\Delta_u|<\delta\le 1/4<\pi/4$. The trace vanishes
if the remaining Pauli has any $X$ or $Y$ factor, or a residual $Z$
factor on an unaddressed site; otherwise its normalized magnitude is a
product over addressed sites of $|\cos\Delta_u|$ or $|\sin\Delta_u|$,
each at most $\cos(2^{-2h}\delta)\le\exp(-2^{-4h}\delta^2/2)$.
\end{proof}

\subsection{Scaling across $n$ bits via a large-girth scheduled graph}
\label{bell:assignment}

To apply Lemma~\ref{bell:circuit-lemma} simultaneously across many
blocks while suppressing every nonzero input, we connect $2q$ parity
checks ($A$) and $q$ Bell-pair blocks ($B$) via a bipartite graph whose
$N=pq$ edges correspond to the tested input qubits $x$. Here we set
$q=\lfloor n/(p+4h+2)\rfloor$, partitioning the $n$ input qubits into $N=pq$
tested input qubits $x$ and $k=n-N=(4h+2)q+O_h(1)$ remaining input qubits $z$ (enough to
hold the $2q$ parity qubits and $4hq$ Bell-pair qubits borrowed in
Appendix~\ref{bell:borrowing}). The graph serves two roles: partitioning
its edges into $p$ matchings ensures that all $q$ blocks execute
Lemma~\ref{bell:circuit-lemma} in parallel with disjoint fanout supports
at each position $j\in\{1,\dots,p\}$, while logarithmic girth forces any
nonzero input with nonzero joint return amplitude to activate either
$\Omega(\log n)$ degree-two blocks or $n^{\Omega(1)}$ active blocks in
total.

\begin{lemma}[Large-girth scheduled assignment]
\label{bell:graph-lemma}
Let $r$ be the largest nonnegative integer satisfying
\begin{equation}
 p\sum_{i=0}^r(p-1)^{2i}<q,
 \label{bell:radius}
\end{equation}
assuming one exists. Then in deterministic polynomial time one can
construct a bipartite graph between $2q$ vertices in $A$ and $q$
vertices in $B$ with $N=pq$ edges (labeled by the input qubits $x$) such
that every $B$ vertex has degree $p$, every $A$ vertex has degree at
most $p$, the girth is at least $g=2r+4$ (satisfying
$g\ge(\log_2 n)/(2\log_2 p)$ for sufficiently large $n$ at fixed $h$),
and the edges are partitioned into $p$ edge-disjoint matchings (with
pairwise vertex-disjoint edges within each matching), indexed by
positions $j\in\{1,\dots,p\}$.
\end{lemma}

\begin{proof}
Process the $B$ vertices in order, adding $p$ incident edges to each
before moving on. At each insertion, breadth-first exploration to
distance $2r+1$ from the current $B$ vertex reaches at most
$p\sum_{i=0}^r(p-1)^{2i}<q$ vertices in $A$, while fewer than $q$
vertices in $A$ have reached degree $p$ because fewer than $pq$ edges
exist so far. Connecting to the first unsaturated $A$ vertex outside
this ball therefore succeeds at every step and avoids all cycles shorter
than $g=2r+4$; maximality of $r$ gives $g\ge(\log_2 n)/(2\log_2 p)$ for
all sufficiently large $n$.

To schedule the edges, add $q$ dummy $B$ vertices absorbing all unused
degrees in $A$ to obtain a $p$-regular bipartite multigraph. By Hall's
theorem (since every subset on one side has at least as many neighbors
on the other by edge counting), iteratively extracting $p$ perfect
matchings partitions all edges into $p$ matchings in polynomial time.
Restricting to the real edges assigns each input qubit in $x$ a position
$j\in\{1,\dots,p\}$ with pairwise disjoint supports per position.
\end{proof}

Running Lemma~\ref{bell:circuit-lemma} in parallel across all $q$ blocks
along the $p$ disjointly scheduled matching layers of
Lemma~\ref{bell:graph-lemma} defines the joint test unitary $W$ on the
$N$ input qubits $x$ and $(4h+2)q$ check qubits. Since the $N=4h^2 q$
two-target input-controlled fanouts have arity $3N$ and the $q$ blocks contribute
at most $(7h^2+23h+4)q = \tfrac{7}{4}N+(23h+4)q$ in parallel, $W$
satisfies
\begin{equation}
 S(W)\le \tfrac{19}{4}N+(23h+4)q,
 \qquad
 \operatorname{depth}(W)\le 10h^2+2h+8 .
 \label{bell:W-cost}
\end{equation}

\begin{proposition}[Global zero-return amplitude bound]
\label{bell:global-bias}
Fix $h\ge 2$ and set $\gamma=1/(128\lceil\log_2 p\rceil)$ and
\begin{equation}
 \delta=(\pi/16)\,2^{-\lceil \gamma\lceil\log_2(n+1)\rceil\rceil}.
 \label{bell:delta}
\end{equation}
Then the maximum zero-return amplitude magnitude $\beta_n$ of $W$ over
all nonzero computational basis inputs $x\in\{0,1\}^N$ (with check registers
initialized to $\ket{0}$) satisfies
\begin{equation}
 \beta_n\le \exp[-\Omega_h((\log n)^2)] .
 \label{bell:beta-bound}
\end{equation}
\end{proposition}

\begin{proof}
For any nonzero $x\in\{0,1\}^N$, the joint zero-return amplitude factors
across all $A$ and $B$ vertices and vanishes if any $A$ vertex has odd
selected degree or any $B$ vertex has selected degree one
(Lemma~\ref{bell:trace-lemma}). Otherwise, pairing the even number of
active edges at each $A$ vertex yields a graph $H_x$ on the active $B$
vertices with minimum degree at least two and (as in
Lemma~\ref{upper:dependency}) girth at least $g/2$.

If $H_x$ has at least $g/4$ vertices of degree two, multiplying the
degree-two bound $\delta$ from Lemma~\ref{bell:trace-lemma} gives
amplitude at most $\delta^{g/4}$. Otherwise, $H_x$ has fewer than $g/4$
degree-two vertices. Suppressing them by contracting maximal degree-two
paths leaves a nonempty multigraph of minimum degree at least three
(since girth $\ge g/2$ prevents any component from consisting solely of
degree-two vertices). Any cycle of length $a$ in this reduced multigraph
expands to a cycle of fewer than $a+g/4$ edges in $H_x$, so the reduced
multigraph has girth strictly exceeding $g/4$; breadth-first expansion
to radius $\lfloor(g/4-1)/2\rfloor$ is therefore a tree branching by at
least two at each interior node, forcing $v\ge 2^{g/8-O(1)}$ active $B$
vertices.

At fixed $h$, Eq.~\eqref{bell:delta} gives $\delta=\Theta(n^{-\gamma})$ and
Lemma~\ref{bell:graph-lemma} gives
$g\ge(\log_2 n)/(2\log_2 p)=\Omega(\log n)$. The first case gives
$\delta^{g/4}\le\exp[-\Omega_h((\log n)^2)]$. In the second case,
$v\ge n^{1/(32\lceil\log_2 p\rceil)}$ eventually, so multiplying
Lemma~\ref{bell:trace-lemma}'s general bound over all $v$ active $B$
vertices yields $\exp(-2^{-4h}\delta^2 v/2)\le\exp[-n^{\Omega_h(1)}]$
since $2\gamma=1/(64\lceil\log_2 p\rceil)<1/(32\lceil\log_2 p\rceil)$.
\end{proof}

\subsection{Register borrowing and proof of Theorem~\ref{thm:bell}}
\label{bell:borrowing}

To keep fresh workspace sublinear despite the $(4h+2)q=\Theta_h(n)$
check qubits of $W$, we place those check qubits inside the $k$-bit
register $z$ and run a five-step oracle using one fresh flag qubit and
the $s=1$ oracle of Theorem~\ref{thm:upper}:
(1)~compute $\OR_k(z)$ into the flag qubit;
(2)~apply $W$ controlled by $x$ onto the borrowed positions of $z$;
(3)~compute $\OR_{k+1}$ on the flag qubit and all $k$ qubits of $z$ into
the answer qubit;
(4)~apply $W^\dagger$; and
(5)~uncompute the flag qubit via the inverse of step~(1).

\begin{lemma}[Coherent error and resources with borrowed registers]
\label{bell:borrow-lemma}
Let $\beta_n$ be as in Proposition~\ref{bell:global-bias} and
$\epsilon_{14}(t)$ be the coherent error of Theorem~\ref{thm:upper} at
$s=1$ on $t$ inputs. The five-step oracle uses $o(n)$ fresh workspace,
total arity at most $2S(W)+42k+o(n)$, depth at most
$2\operatorname{depth}(W)+138$, and has coherent $\OR_n$ error
\begin{equation}
 \epsilon_n\le 2\beta_n+2\epsilon_{14}(k)+\epsilon_{14}(k+1) .
 \label{bell:borrow-error}
\end{equation}
\end{lemma}

\begin{proof}
With ideal shorter oracles in steps~(1), (3), and~(5), the error
vanishes identically on the subspace $z\ne 0$ (step~(1) sets the flag to
$1$, step~(3) flips the answer regardless of $W$, and step~(4) restores
$z$ via $W^\dagger W=I$). On the orthogonal subspace $z=0$, the borrowed
registers begin in $\ket{0}$: $x=0$ incurs zero error ($W=I$), while for
each $x\ne 0$ the zero-return component causing step~(3) to miss the
flip has norm at most $\beta_n$. As in Lemma~\ref{upper:bias-to-or},
$\opnorm{I-X}=2$ and orthogonality of $(x,z)$ sectors give coherent
error at most $2\beta_n$ on arbitrary superpositions.

Replacing the three ideal calls one by one with disjoint clean scratch
(using $\opnorm{V^\dagger J-JU^\dagger}=\opnorm{VJ-JU}$ for the inverse
in step~(5)) adds at most $2\epsilon_{14}(k)+\epsilon_{14}(k+1)$ by the
triangle inequality, yielding Eq.~\eqref{bell:borrow-error}. The flag
and three calls use $1+o(k)=o(n)$ fresh workspace, arity at most
$3\cdot 14k+o(n)=42k+o(n)$, and depth at most $3\cdot 46=138$
(Section~\ref{upper:constants}).
\end{proof}

\begin{proof}[Proof of Theorem~\ref{thm:bell}]
Fix $h\ge 2$ with $p=4h^2$ and $q=\lfloor n/(p+4h+2)\rfloor$, falling
back to Theorem~\ref{thm:upper} ($s=1$) at the finitely many lengths
where Eq.~\eqref{bell:radius} has no solution. Otherwise, combine
Lemmas~\ref{bell:circuit-lemma}, \ref{bell:graph-lemma},
and~\ref{bell:borrow-lemma} with Proposition~\ref{bell:global-bias}.
Since $k=\Theta_h(n)$, Eq.~\eqref{eq:headline-uniform} makes
$2\epsilon_{14}(k)+\epsilon_{14}(k+1)<\exp[-c(\log n)^2]$ for every
$c>0$ and large $n$, so Eq.~\eqref{bell:borrow-error} gives
$\epsilon_n\le\exp[-\Omega_h((\log n)^2)]$ with $o(n)$ fresh workspace.

Substituting $N=4h^2 q$, $k=(4h+2)q+O_h(1)$, and
$n=(4h^2+4h+2)q+O_h(1)$ into Eq.~\eqref{bell:W-cost} and
Lemma~\ref{bell:borrow-lemma} gives
\begin{equation}
 S(n)\le 2S(W)+42k+o(n)
     \le (38h^2+214h+92)q+o(n)
     = \left(\frac{19}{2}+\frac{176h+73}{4h^2+4h+2}\right)n+o(n),
\end{equation}
establishing $S(n)\le C(h)n+o(n)$, and depth at most
$2(10h^2+2h+8)+138=20h^2+4h+154$ (note that some parity target receives
at least $p/2$ fanouts per pass, so $\Omega(h^2)$ layers are inherent to
this fanout schedule). Setting $h=\max\{2,\lceil 44/\eta\rceil\}$ gives
$C(h)\le 9.5+\eta$ at depth $O(1+\eta^{-2})$. The compiler runs in
deterministic polynomial time, and every rotation angle has an exact
symbolic description of $O(h+\log n)$ bits.
\end{proof}

\begin{remark}[Arity and compression]
A slightly larger arity coefficient allows us to test the same $p=4h^2$
input qubits using only $O(\log h)$ Bell pairs per block. Take one
left site $u$ and $m=\lceil\log_2(p/2)\rceil$ right sites. Visit the
first $p/2$ subsets $S$ of the right sites in Gray code order, starting
with the empty set. For each $S$, use the two base Paulis
$X_u\prod_{v\in S} Z_v$ and $Y_u\prod_{v\in S} Z_v$ with global
perturbations $\delta 2^{-j}$ ($j=1,\dots,p$) on the single left site
$u$. These strings are distinct, so the proof of
Lemma~\ref{bell:trace-lemma} applies with the corresponding
$\cos(2^{-p}\delta)$ trace bound.

Consecutive subsets differ at one site, so one CNOT updates the
neighborhood of $u$. The two fanouts, one CNOT, and two basis rotations
cost at most $10$ units of arity per pair of inputs per pass, with
$O(m)$ additional arity per block for preparation and cleanup. Including
the parity checks, we now borrow $2m+4$ qubits per $4h^2$ inputs,
compared with $4h+2$ in Theorem~\ref{thm:bell}. Taking
$q=\lfloor n/(p+2m+4)\rfloor$ in Lemma~\ref{bell:borrow-lemma} thus
gives $S(n)\le (10+O((\log h)/h^2))n+o(n)$ with the same coherent error
bound.
\end{remark}

\section{Explicit inverse-Ackermann lower-bound rates}
\label{app:ackermann}

In this appendix we fix concrete parameter choices in the depth
induction of Lemma~\ref{lower:selection} and derive explicit superlinear
size lower bounds for exact $\OR_n$ at every fixed depth. The mechanism
is simple: at depth $d$, Lemma~\ref{lower:selection} constructs
$J=\Theta(C)$ arity intervals whose endpoints grow by invoking the
depth-$(d-1)$ threshold on parameters scaling with the previous
endpoint. Iterating a depth-$(d-1)$ growth function $\Theta(C)$ times
ascends one level of the Ackermann hierarchy per layer, so inverting
the resulting threshold $N_0(D,C,1,0)\le n$ yields an
inverse-Ackermann-type lower bound at every fixed depth $D$ (and
$\Omega(n\log^* n)$ at depth $2$).

\paragraph{Fast-growing hierarchy.}
For integers $k\ge 0$ and $x\ge 1$, define
$A_k:\mathbb Z_{\ge 1}\to\mathbb Z_{\ge 1}$ by
\begin{equation}
 A_0(x)=2^x,\qquad
 A_k(x)=A_{k-1}^{(x)}(1)\quad(k\ge 1),
 \label{ack:hierarchy}
\end{equation}
where $f^{(r)}$ denotes the $r$-fold composition of $f$
($f^{(0)}(u)=u$, $f^{(r+1)}(u)=f(f^{(r)}(u))$). In particular,
$A_1(x)$ is the base-$2$ exponential tower of height $x$
($A_1(1)=2$, $A_1(2)=4$, $A_1(3)=16$, \dots). By induction on $k$ and
$x$, each $A_k$ is strictly increasing in $x$, satisfies
$A_k(x)\ge A_{k-1}(x)\ge\dots\ge A_0(x)=2^x>x$, and obeys the
composition identity
\begin{equation}
 A_{k-1}^{(y)}\!\bigl(A_k(x)\bigr)=A_k(x+y)
 \qquad(k\ge 1,\ x,y\ge 1).
 \label{ack:compose}
\end{equation}
For $n\ge 2$ and $k\ge 0$, define the inverse
$A_k^{-1}(n)\coloneqq\max\{x\ge 1:A_k(x)\le n\}$, so
$A_1^{-1}(n)=\Theta(\log^* n)$.

\paragraph{Explicit parameter choices.}
For every integer $d\ge 0$, real $C\ge 1$, and integers $B\ge 1$ and
$t\ge 0$, fix the constants in Lemma~\ref{lower:selection}
deterministically as follows:
\begin{itemize}[leftmargin=1.5em,itemsep=0.25em]
\item At $d=0$, take $\beta=\tfrac12$, $\tau_{\max}=t$, and $N_0=2$
(Eq.~\eqref{lower:selection-base}).
\item At $d\ge 1$, set $J=\lfloor 4C\rfloor+1$ (so $4C<J\le 5\lceil C\rceil$)
and $T_1=3$. For $j=1,\dots,J$, invoke depth $d-1$ on
$(C_j,B_j,t_j)=(2CBT_j,BT_j,t+B)$ from Eq.~\eqref{lower:recursive-parameters}
to obtain $(\beta_j,\tau_j,N_{0,j})$, set
\begin{equation}
 U_j=\left\lceil\max\!\left\{T_j+1,\ 8C,\
     \frac{2^{d+1}CBT_j}{\beta_j}\,2^{\tau_j}\right\}\right\rceil,
 \qquad T_{j+1}=U_j,
 \label{ack:explicit-U}
\end{equation}
and define $(\beta,\tau_{\max},N_0)$ by Eq.~\eqref{lower:uniform-constants}.
\end{itemize}
To track all three recursive constants simultaneously, write
\begin{equation}
 M_d(C,B,t)\coloneqq\max\!\left\{\beta(d,C,B,t)^{-1},\ 2^{\tau_{\max}(d,C,B,t)},\ N_0(d,C,B,t)\right\},
 \qquad
 X\coloneqq\lceil C\rceil+B+t\ge 2.
\end{equation}

\begin{lemma}[Ackermann-hierarchy threshold bound]
\label{ack:bound}
With the explicit choices above, for every $C\ge 1$, $B\ge 1$, and
$t\ge 0$:
\begin{enumerate}[leftmargin=1.5em,itemsep=0.25em]
\item At depth $d=1$,
\begin{equation}
 N_0(1,C,B,t)=\beta(1,C,B,t)^{-1}=M_1(C,B,t)
 \le \bigl(12CB2^{t+B}\bigr)^{5\lceil C\rceil}
 \le 2^{20X^2}.
 \label{ack:d1-bound}
\end{equation}
\item For every fixed depth $d\ge 2$, there is an explicit integer
constant $c_d\ge 1$ (with $c_2=16$) such that
\begin{equation}
 M_d(C,B,t)\le A_{d-1}(c_d X).
 \label{ack:general-bound}
\end{equation}
\end{enumerate}
\end{lemma}

\begin{proof}
We establish Eq.~\eqref{ack:d1-bound} directly and then prove
Eq.~\eqref{ack:general-bound} by induction on $d\ge 2$.

\medskip\noindent\emph{Step 1: Reduction to the final endpoint $T_{J+1}$.}
First, a short induction on $d\ge 0$ shows that $\beta(d,C,B,t)^{-1}$ is
an integer at least $2$ and $N_0(d,C,B,t)=\beta(d,C,B,t)^{-1}$
identically: both equal $2$ at $d=0$, and at $d\ge 1$, if
$N_{0,j}=\beta_j^{-1}\in\mathbb Z_{\ge 2}$ for each $j$, then
$2BT_jN_{0,j}=2BT_j\beta_j^{-1}\in\mathbb Z_{\ge 12}$, so
Eq.~\eqref{lower:uniform-constants} gives
$N_0=\max_j(2BT_j\beta_j^{-1})=\beta^{-1}\in\mathbb Z_{\ge 2}$.

Next, for every $d\ge 1$ and $1\le j\le J$, since $C,B\ge 1$,
$T_j\ge 3$, $\beta_j^{-1}\ge 2$, and $2^{\tau_j}\ge 1$,
\begin{equation}
 2^{d+1}CBT_j\beta_j^{-1}2^{\tau_j}
 \ge 8CBT_j
 > \max\{T_j+1,\ 8C\},
 \label{ack:max-dominates}
\end{equation}
so the third argument always attains the maximum in
Eq.~\eqref{ack:explicit-U}. Because $T_j$ increases strictly with $j$
and $U_j$ dominates both $2BT_j\beta_j^{-1}$ and $2^{\tau_j}$, we have
$M_d(C,B,t)\le T_{J+1}$. Moreover, since this third argument is at least
$24$ (and at least $48$ at $d=1$), taking the ceiling increases it by
less than a factor of $2$ (and less than $9/8$ at $d=1$).

\medskip\noindent\emph{Step 2: Depth $d=1$.}
Every recursive call at depth $0$ has $\beta_j=\tfrac12$ and
$\tau_j=t+B$, so Eq.~\eqref{ack:explicit-U} simplifies to
\begin{equation}
 T_{j+1}=U_j=\bigl\lceil 8CB2^{t+B}T_j\bigr\rceil\le 9CB2^{t+B}T_j.
\end{equation}
Iterating from $T_1=3$ gives $T_J\le 3(9CB2^{t+B})^{J-1}$. Since
$\beta^{-1}=N_0=4BT_J\ge 2^{t+B}$ and $J\le 5\lceil C\rceil$,
\begin{equation}
 M_1(C,B,t)=4BT_J
 \le 12B\bigl(9CB2^{t+B}\bigr)^{5\lceil C\rceil-1}
 \le \bigl(12CB2^{t+B}\bigr)^{5\lceil C\rceil}.
\end{equation}
By AM--GM, $CB\le \lceil C\rceil B\le X^2/4$, so
$12CB2^{t+B}\le 3X^2\cdot 2^{X-1}\le 2^{4X}$ for all $X\ge 2$. Raising
to the power $5\lceil C\rceil\le 5X$ yields $M_1(C,B,t)\le 2^{20X^2}$,
proving Eq.~\eqref{ack:d1-bound}.

\medskip\noindent\emph{Step 3: One-step recursion for $d\ge 2$.}
At any depth $d\ge 2$ and step $1\le j\le J$, the recursive input size
$X_j\coloneqq\lceil C_j\rceil+B_j+t_j$ satisfies
\begin{equation}
 X_j\le 2X^2T_j+XT_j+X\le 4X^2T_j
 \qquad(X\ge 2,\ T_j\ge 3).
\end{equation}
Writing $W_j\coloneqq M_{d-1}(C_j,B_j,t_j)$ and using the ceiling factor
of at most $2$ in Eq.~\eqref{ack:explicit-U} gives the step bound
\begin{equation}
 T_{j+1}=U_j\le 2^{d+2}CBT_j\beta_j^{-1}2^{\tau_j}
 \le 2^{d+2}X^2T_j W_j^2.
 \label{ack:step}
\end{equation}

\medskip\noindent\emph{Step 4: Depth $d=2$.}
Applying Eq.~\eqref{ack:d1-bound} to $X_j\le 4X^2T_j$ gives
$W_j\le 2^{20X_j^2}\le 2^{320X^4T_j^2}$, so Eq.~\eqref{ack:step} yields
$T_{j+1}\le 16X^2T_j\cdot 2^{640X^4T_j^2}$. Rescaling by
$Y_j\coloneqq 30X^2T_j\ge 360$, we have $640X^4T_j^2<Y_j^2$ and
$480X^4T_j<900X^4T_j^2=Y_j^2$, so
\begin{equation}
 Y_{j+1}=30X^2T_{j+1}
 \le Y_j^2\cdot 2^{Y_j^2}
 \le 2^{2Y_j^2}
 < 2^{2^{Y_j}}
 = A_0^{(2)}(Y_j),
\end{equation}
using $2y^2<2^y$ for all $y\ge 7$. At $j=1$,
$Y_1=90X^2\le 2^{7+2X}\le 2^{6X}\le A_1(6X)$ for all $X\ge 2$.
Iterating $J\le 5X$ times and applying Eq.~\eqref{ack:compose} gives
\begin{equation}
 M_2(C,B,t)\le T_{J+1}<Y_{J+1}
 \le A_0^{(10X)}\!\bigl(A_1(6X)\bigr)
 = A_1(16X),
\end{equation}
establishing Eq.~\eqref{ack:general-bound} at $d=2$ with $c_2=16$.

\medskip\noindent\emph{Step 5: Inductive step ($d\ge 3$).}
Assume Eq.~\eqref{ack:general-bound} holds at depth $d-1$ with constant
$c_{d-1}\ge 1$, so $W_j\le A_{d-2}(4c_{d-1}X^2T_j)$. Set
$K\coloneqq 4c_{d-1}X^2$ and
$Y_j\coloneqq\max\{KT_j,\ 2^{d+2}X^2\}\ge 48$. Multiplying
Eq.~\eqref{ack:step} by $K$ gives
\begin{equation}
 KT_{j+1}\le 2^{d+2}X^2(KT_j)\bigl(A_{d-2}(KT_j)\bigr)^2
 \le Y_j^2\bigl(A_{d-2}(Y_j)\bigr)^2
 \le \bigl(A_{d-2}(Y_j)\bigr)^4.
\end{equation}
Writing $a\coloneqq A_{d-2}(Y_j)\ge 2^{48}>16$, we have
$a^4\le 2^a=A_0(a)\le A_{d-2}(a)=A_{d-2}^{(2)}(Y_j)$. Since
$A_{d-2}^{(2)}(Y_j)>Y_j\ge 2^{d+2}X^2$, this implies
$Y_{j+1}\le A_{d-2}^{(2)}(Y_j)$ for every $1\le j\le J$.

Finally, let $b_d\coloneqq\lceil\log_2(12c_{d-1}+2^{d+2})\rceil\ge 1$.
For $X\ge 2$,
$Y_1\le (12c_{d-1}+2^{d+2})X^2\le 2^{b_d+2X}\le 2^{(b_d+2)X}\le A_{d-1}((b_d+2)X)$.
Iterating $J\le 5X$ times and applying Eq.~\eqref{ack:compose} yields
\begin{equation}
 M_d(C,B,t)\le T_{J+1}\le Y_{J+1}
 \le A_{d-2}^{(10X)}\!\bigl(A_{d-1}((b_d+2)X)\bigr)
 = A_{d-1}((b_d+12)X),
\end{equation}
completing the induction with $c_d\coloneqq b_d+12$.
\end{proof}

\begin{corollary}[Explicit superlinear size lower bounds at fixed depth]
\label{ack:rate}
For exact clean $\OR_n$ in the circuit model of Section~\ref{sec:model}:
\begin{enumerate}[leftmargin=1.5em,itemsep=0.25em]
\item At depth $D=1$, any exact circuit obeys $S(n)=\Omega(n\log n/\log\log n)$.
\item At depth $D=2$, any exact circuit obeys $S(n)=\Omega(n\log^* n)$.
\item At every fixed depth $D\ge 2$, any exact circuit obeys
$S(n)=\Omega\!\left(n\,A_{D-1}^{-1}(n)\right)$, and any exact unitary
Boolean evaluator of depth $D$ obeys
$S(n)=\Omega\!\left(n\,A_{2D}^{-1}(n)\right)$.
\end{enumerate}
\end{corollary}

\begin{proof}
For an exact clean $\OR_n$ circuit $V$ of depth $D$ and size at most
$Cn$ ($C\ge 1$), applying Section~\ref{lower:subsec-witness} to all
$m=n$ inputs ($B=1$, $t=0$, so $X=\lceil C\rceil+1$) gives
$\epsilon(V)\ge 2^{-n}>0$ whenever $n\ge N_0(D,C,1,0)$, contradicting
exactness. Hence $S(n)>Cn$ whenever $N_0(D,C,1,0)\le n$.

At $D=1$, Lemma~\ref{ack:bound}(1) gives
$N_0(1,C,1,0)\le (24C)^{5\lceil C\rceil}\le n$ for
$C=\Omega(\log n/\log\log n)$. At $D\ge 2$, Lemma~\ref{ack:bound}(2)
gives $N_0(D,C,1,0)\le A_{D-1}(c_D(\lceil C\rceil+1))$, which is at most
$n$ for $C=\lfloor A_{D-1}^{-1}(n)/c_D\rfloor-1$, yielding
$S(n)=\Omega(n\,A_{D-1}^{-1}(n))$ (and $S(n)=\Omega(n\log^* n)$ at
$D=2$). Finally, for an exact unitary Boolean evaluator $E$ of depth $D$
and size at most $Cn$, the copy-and-uncompute circuit $V$ of
Theorem~\ref{lower:boolean} has depth $2D+1$ and size at most
$(2C+2)n$, giving $S(n)=\Omega(n\,A_{2D}^{-1}(n))$ by the same
inversion.
\end{proof}

\bibliographystyle{alpha}
\bibliography{main}
\end{document}